\documentclass[sigconf,10pt,nonacm,screen]{acmart}
\makeatletter\@ACM@balancefalse\makeatother
\usepackage{xspace}
\usepackage{tabularx}
\usepackage{colortbl}
\usepackage{siunitx}
\usepackage{cleveref}

\crefname{section}{\S}{\S\S}
\crefname{figure}{Fig.}{Figs.}
\crefname{table}{Table}{Tables}
\crefname{equation}{Eq.}{Eqs.}
\crefname{appendix}{Appendix}{Appendices}

\newcommand{\ttf}[1]{\textbf{\textit{#1}}}

\newcommand{\name}{\textsf{SWiFi}\xspace}
\newcommand{\siderix}{\textsf{Siderix}\xspace}

\title[\name{}: An Open-Source Wi-Fi 8 System Compiled with Siderix]
  {\name{}: An Open-Source Wi-Fi~8 System\texorpdfstring{\\}{ }Compiled with Siderix}
\author{Wuqiong Zhao}
\affiliation{%
  \institution{University of California San Diego}
  \city{La Jolla}
  \state{California}
  \country{USA}
}
\email{wqzhao@ucsd.edu}
\author{Xinyu Zhang}
\affiliation{%
  \institution{University of California San Diego}
  \city{La Jolla}
  \state{California}
  \country{USA}
}
\email{xyzhang@ucsd.edu}

\begin{abstract}
We present \name{}, an open-source standalone dual-band multi-link operation (MLO) Wi-Fi~8 system implemented on a single AMD RFSoC~4x2 board with an external direct-RF front-end.
\name{} is built with \siderix{}, an automated software-to-hardware compilation and verification framework.
From a single executable Rust specification, \siderix{} compiles and verifies the entire \name{} FPGA fabric (dual-band IEEE~802.11a/b/g/n/ax/be and P802.11bn PHYs, autonomous low-MAC, a CPU-bypass \qty{100}{GbE} data plane, inline WPA3 encryption, and IEEE~802.11bf channel state information export) without manually writing protocol RTL, while ARM Linux runs control and sensing DSP.
Running at \qty{250}{MHz} on RFSoC~4x2, \name{} serves an unmodified commercial Wi-Fi~7 smartphone over the air at \qty{1125.6}{Mb/s} WPA3 4096-QAM UDP (\qty{667.3}{Mb/s} TCP) downlink, \qty{439.2}{Mb/s} uplink, dual-band simultaneous transmit and receive (STR) MLO (+67.3\% NLOS TCP gain), zero-blackout Wi-Fi~8 packet duplication (UHR-DUP) failover, \qty{3.15}{ms} loaded round-trip time (RTT), and live integrated sensing and communications (ISAC).
\name{} demonstrates how \siderix{} (\url{https://siderix.io}) enables rapid, standards-based wireless hardware development from software, with the complete open-source system released at \url{https://github.com/siderix/swifi}.

\end{abstract}

\begin{document}
\begin{teaserfigure}
  \centering
  \includegraphics{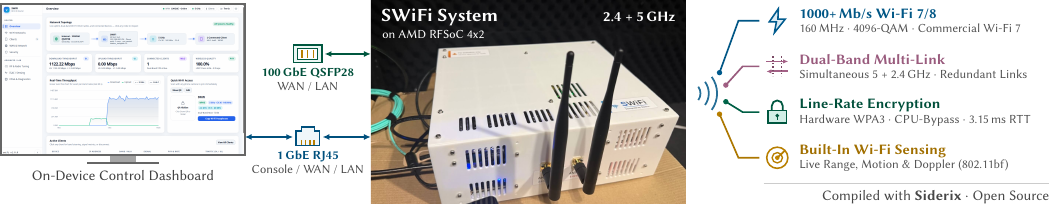}
  \vspace{-8pt}
  \caption{\name{}: an open-source standalone Wi-Fi~8 system compiled with \siderix{} on AMD RFSoC~4x2.}
  \Description{Three-panel overview of the SWiFi open-source Wi-Fi 8 system: on the left, the on-device web dashboard and 100 GbE WAN plus 1 GbE LAN connections; in the center, a photograph of the white enclosed SWiFi hardware prototype with dual 2.4 GHz and 5 GHz antennas and fiber backhaul; on the right, four highlight cards summarizing 1000+ Mb/s Wi-Fi 7/8 (1.13 Gb/s WPA3 4096-QAM OTA), Dual-Band Multi-Link STR and hardware UHR-DUP, line-rate hardware WPA3 encryption with 3.15 ms loaded RTT, and live IEEE 802.11bf ISAC sensing compiled from Rust with Siderix.}
  \label{fig:teaser}
  \vspace{1em}
\end{teaserfigure}
\maketitle

\section{Introduction}
Wi-Fi~7 (IEEE~802.11be, extremely high throughput, EHT)~\cite{std:ieee80211be} and draft Wi-Fi~8 (IEEE~P802.11bn, ultra-high reliability, UHR)~\cite{std:ieee80211bn,giordano2024wifi8,reshef2022wifi8} expand wireless LANs well beyond raw peak rate.
Alongside \qty{160}{MHz} 4096-QAM channels and doubled-length low-density parity-check (LDPC) codewords ($2\times$LDPC, $L=3888$), they introduce reliability-focused mechanisms spanning distributed resource units (\texttt{dRU}), enhanced long range (UHR-ELR), non-primary channel access (NPCA), coordinated spatial reuse (Co-SR), and dual-band simultaneous transmit and receive (STR) multi-link operation (MLO) with packet duplication (UHR-DUP), deployed alongside WPA3 authenticated encryption~\cite{std:wpa3}.
Meanwhile, IEEE~802.11bf integrated sensing and communications (ISAC)~\cite{std:ieee80211bf} repurposes per-subcarrier channel state information (CSI) from live frames for ranging, micro-Doppler, and blockage awareness.
Yet any practical Wi-Fi system serving unmodified commercial smartphones must still preserve legacy IEEE~802.11a/b/g/n/ax interoperability~\cite{std:ieee80211-2020,std:ieee80211ax}, meet deterministic \qty{16.0}{\us} orthogonal frequency-division multiplexing (OFDM; \qty{10.0}{\us} direct-sequence spread spectrum, DSSS) short interframe space (SIFS) turnarounds, and sustain gigabit-class frame aggregation and inline encryption at line rate.

Open wireless platforms have long struggled to reconcile standards breadth, hardware timing determinism, and development velocity.
Host software-defined radios (SDRs) such as GNU Radio \texttt{gr-ieee802-11}~\cite{bloessl2018performance} and Sora~\cite{tan2011sora} lower the barrier to physical-layer (PHY) prototyping, but host bus latency and OS jitter prevent deterministic \qty{16.0}{\us} SIFS compliance at wideband Wi-Fi~7/8 rates.
FPGA testbeds such as OpenWiFi~\cite{jiao2020openwifi} and WARP~\cite{murphy2006warp,online:mango80211} close real-time medium access control (MAC) loops in hardware, yet remain confined to IEEE~802.11a/g/n because manually evolving and verifying register-transfer level (RTL) designs across wideband 4096-QAM, multi-code LDPC, compressed BlockAck (BA), gigabit aggregation, inline encryption, and non-blocking CSI export is prohibitively slow.
High-level synthesis (HLS)~\cite{online:vitis_hls,online:xls,kastner2018parallel,zhao2024flexible} and hardware or wireless domain-specific languages (DSLs) such as Chisel~\cite{bachrach2012chisel}, Spatial~\cite{koeplinger2018spatial}, and Ziria~\cite{stewart2015ziria} speed up isolated digital signal processing (DSP) kernels, but still leave multi-rate full-stack composition, vendor IP co-scheduling, and board-level SoC integration manual.

Modern radio-frequency system-on-chip (RFSoC) platforms~\cite{online:rfsoc4x2} integrate an ARM Linux processing system (PS), FPGA programmable logic (PL), hardened soft-decision forward error correction (SD-FEC) and \qty{100}{GbE} cores, and direct-RF converters on one die.
Building on \siderix{}~\cite{online:siderix}, an automated software-to-hardware compiler and declarative SoC-integration framework, \name{} (\cref{fig:teaser}) compiles the entire real-time Wi-Fi~7/8 PHY, low-MAC, \qty{100}{GbE}-attached PL data plane, inline authenticated encryption with associated data (AEAD), and CSI export fabric from a single executable Rust codebase without manually writing protocol Verilog, while ARM Linux runs the high-MAC, WPA3 simultaneous authentication of equals (SAE), dynamic host configuration protocol for IPv4 (DHCPv4), \qty{1}{GbE} compatibility routing, and on-device sensing DSP (\cref{tab:swifi-summary}).

\begin{table}[t]
  \centering
  \caption{Summary of \name{} capabilities and RFSoC~4x2 deployment.}
  \label{tab:swifi-summary}
  \footnotesize
  \setlength{\tabcolsep}{3.5pt}
  \renewcommand{\arraystretch}{1.08}
  \begin{tabularx}{\columnwidth}{>{\raggedright\arraybackslash}p{0.20\columnwidth}>{\raggedright\arraybackslash}X}
    \toprule
    \textbf{Layer} & \textbf{Specification and Verified Capability} \\
    \midrule
    \rowcolor{black!5}\textbf{Standards} & IEEE~802.11a/b (1--2\,Mb/s RX)/g/n/ax/be (OTA Wi-Fi~7), P802.11bn (Wi-Fi~8 UHR, RTL cosim + 11be-compat.\ OTA), 802.11bf CSI/\allowbreak ISAC \\
    \textbf{Dual-Band STR} & Link~0: \qty{5}{GHz}, \qty{20}{}--\qty{160}{MHz} (\qty{1.44}{Gb/s} PHY); Link~1: \qty{2.4}{GHz} (\qty{20}{}--\qty{40}{MHz}) or \qty{5}{GHz} (\qty{20}{}--\qty{80}{MHz}, \qty{0.72}{Gb/s} PHY) + 802.11b DSSS RX; \qty{2.16}{Gb/s} combined \\
    \rowcolor{black!5}\textbf{PHY \& FEC} & BPSK--4096-QAM, $2\times$EHT-LTF + \qty{0.8}{\us} guard interval (GI), dRU-106, UHR-ELR, puncturing, NPCA, Co-SR; 16 QC-LDPC codes on $2\times$ SD-FEC \\
    \textbf{Data Plane \& Low-MAC} & CPU-bypass \qty{100}{GbE} PL data plane (\qty{395.3}{kB} / 256-MPDU DL, 256-bit BA, \qty{64}{KiB} UL, HW STR striping \& UHR-DUP), CSMA/NAV, SIFS ACK/CTS/BA, MLD dedup; PS \qty{1}{GbE} path \\
    \rowcolor{black!5}\textbf{Security} & Cut-through inline PL \texttt{AES-128-CCMP} (\qty{1.60}{Gb/s}) / \texttt{AES-256-GCMP} (\qty{2.29}{Gb/s}) + 48-bit PN replay; WPA2/WPA3-SAE + 802.11w PMF \\
    \textbf{CSI \& ISAC} & Non-blocking per-subcarrier CSI tap (\qty{4}{ns} timestamps); on-device CIR, micro-Doppler, respiration, and proactive MLO steering \\
    \rowcolor{black!5}\textbf{Live OTA} & Commercial OnePlus~13 on RFSoC~4x2: \qty{1125.6}{Mb/s} WPA3 4096-QAM (\qty{1133.2}{Mb/s} open; \qty{1114.0}{Mb/s} MCS~13) UDP DL, \qty{667.3}{Mb/s} TCP DL, \qty{439.2}{Mb/s} UL, \qty{458.7}{Mb/s} STR MLO TCP, \qty{0.0}{s} UHR-DUP fade blackout, \qty{3.15}{ms} loaded RTT, live ISAC \\
    \bottomrule
  \end{tabularx}
\end{table}

\name{} makes four contributions:

\ttf{(1)}
\textbf{Compiled single-chip dual-band STR MLO Wi-Fi~7/8 fabric (\cref{sec:design}).}
One \siderix{}-compiled FPGA core unifies concurrent \qty{160}{MHz} + \qty{80}{MHz} OFDM and 802.11b DSSS radios, hardware CSMA/CA and SIFS replies, and a CPU-bypass \qty{100}{GbE} PL data plane supporting \qty{395.3}{kB} downlink (DL) bursts, \qty{64}{KiB} uplink (UL) aggregation, and unified MLO steering, striping, and UHR-DUP mirroring over one shared 256-bit multi-link device (MLD) scoreboard.

\ttf{(2)}
\textbf{Per-link line-rate cut-through encryption and co-designed Rust high-MAC (\cref{sec:low-mac,sec:swifi-runtime}).}
Pipelined by \siderix{} to one AES round per cycle, our shared inline AEAD engine sustains \qty{1.60}{Gb/s} (\texttt{AES-128-CCMP}) and \qty{2.29}{Gb/s} (\texttt{AES-256-GCMP}) at \qty{250}{MHz}, exceeding the \qty{160}{MHz} modulation and coding scheme (MCS)~13 PHY ceiling without store-and-forward stalls.
In user space, a clean-slate single-binary Rust runtime (\texttt{swifi}) tailors flow offloading, airtime-bounded TCP pacing, per-link BA rate control, WPA3-SAE, DHCPv4, and Linux-backed network address translation (NAT) learning directly around the hardware data plane.

\ttf{(3)}
\textbf{Zero-backpressure CSI export and closed-loop ISAC (\cref{sec:isac}).}
A lower-priority PL collector taps 52--1,992-tone subcarrier estimates with \qty{4}{ns} timestamps without risking demodulation or SIFS stalls, feeding on-device Rust DSP for real-time channel impulse response (CIR, \num{3539.2}~frames per second (FPS) at 256 tones), micro-Doppler (\num{129.2}~FPS), respiration, and proactive MLO blockage steering.

\ttf{(4)}
\textbf{End-to-end verification and live over-the-air evaluation (\cref{sec:evaluation}).}
\name{} achieves below \qty{-68}{dB} digital TX error vector magnitude (EVM) on \qty{20}{MHz} \textsc{Matlab}~R2026b golden vectors, passes real-IP Verilator and Vivado XSim suites, and closes \qty{250}{MHz} timing on RFSoC~4x2 (62.8\% lookup tables (LUTs), 38.6\% DSP slices).
Over the air (OTA), it serves an unmodified OnePlus~13 smartphone at \qty{1125.6}{Mb/s} WPA3 4096-QAM UDP (\qty{1114.0}{Mb/s} MCS~13, \qty{667.3}{Mb/s} TCP) downlink, \qty{439.2}{Mb/s} lossless uplink, \qty{458.7}{Mb/s} STR MLO TCP, zero-blackout UHR-DUP failover, \qty{3.15}{ms} loaded round-trip time (RTT), and concurrent ISAC across \qty{75.6}{GB} with zero direct memory access (DMA) or message integrity check (MIC) errors.

\section{\name{} Overview}
\name{} realizes a standalone dual-band STR MLO Wi-Fi~8 system on a single AMD RFSoC~4x2 (\texttt{xczu48dr})~\cite{online:rfsoc4x2} paired with an external direct-RF front-end~\cite{zhao2026soru}.
Two independent RF chains run concurrently over the on-chip RF data converters (RFDC) for \qty{2161.8}{Mb/s} of combined single-stream (1-SS) PHY capacity: Link~0 serves \qty{5}{GHz} across runtime-selectable 20--\qty{160}{MHz} channels (up to \qty{1441.2}{Mb/s} at 4096-QAM MCS~13), while Link~1 provides 20--\qty{40}{MHz} OFDM on \qty{2.4}{GHz} or 20--\qty{80}{MHz} OFDM on \qty{5}{GHz} (up to \qty{720.6}{Mb/s}) alongside a parallel 1 and \qty{2}{Mb/s} IEEE~802.11b DSSS receiver on \qty{2.4}{GHz} for legacy client probing.

\begin{figure*}[t]
  \centering
  \includegraphics{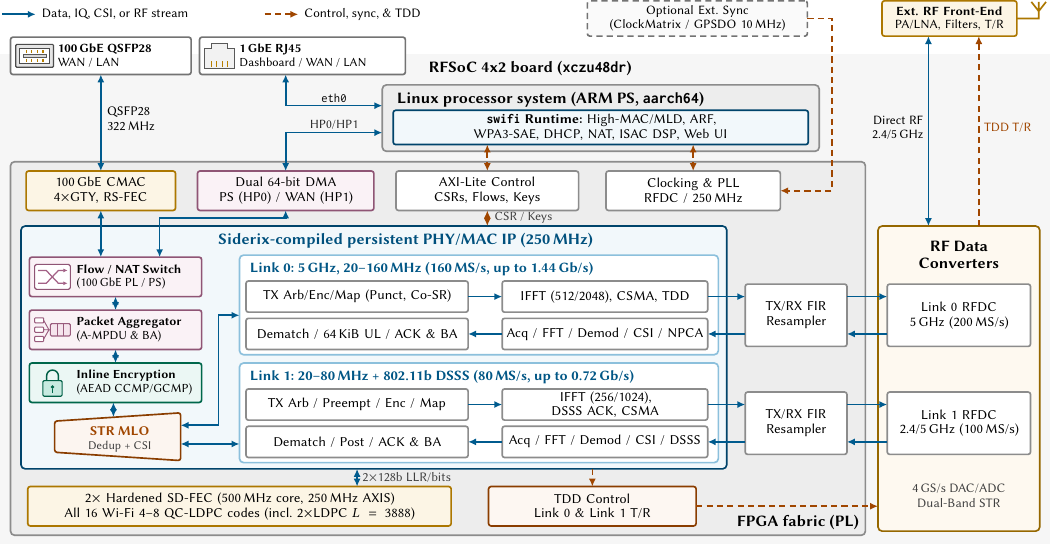}
  \caption{\name{} system architecture on AMD RFSoC~4x2 (\texttt{xczu48dr}).}
  \Description{Full-width block diagram of the SWiFi open-source Wi-Fi 8 system on an AMD RFSoC 4x2 board showing the 100GbE CMAC feeding the hardware PL data plane, cut-through inline encryption, STR MLO dispatch and merge with hardware deduplication, Link 0 (5 GHz 20 to 160 MHz) and Link 1 (20 to 80 MHz OFDM plus 802.11b DSSS), two hardened 500 MHz SD-FEC blocks, TX/RX FIR resamplers, and the external direct-RF front-end alongside the embedded ARM Linux swifi runtime.}
  \label{fig:overview}
\end{figure*}

As shown in \cref{fig:overview}, all microsecond-critical signal processing, medium access, cryptographic streaming, and bulk packet forwarding execute continuously in FPGA PL.
Rather than hand-coding and tuning protocol Verilog, \siderix{} compiles this entire real-time fabric from one persistent Rust dataflow graph into a unified RTL IP and declaratively integrates it with vendor fast Fourier transform (FFT/\allowbreak IFFT) cores, two hardened \qty{500}{MHz} SD-FEC decoders, fractional finite impulse response (FIR) resamplers, the hardened \qty{100}{GbE} CMAC, Advanced eXtensible Interface (AXI) DMAs, and the RFDC~\cite{zhao2026soru}.

In steady state, bulk user traffic bypasses ARM Linux entirely: the PL data plane classifies active flows off \qty{100}{GbE}, aggregates bursts up to \qty{395.3}{kB} in on-chip URAM, streams frames through a cut-through inline WPA3 encryption engine, dispatches them across Link~0 and Link~1 under MLO steering, striping, or UHR-DUP mirroring, and drives selective retries directly from snooped BlockAcks.
Meanwhile, the user-space \texttt{swifi} runtime on ARM Linux attaches over 64-bit AXI DMA to manage association, WPA3-SAE handshakes, rate adaptation, ARP/\allowbreak DHCPv4, IEEE~802.11bf sensing DSP, and compatibility routing over the onboard \qty{1}{GbE} RJ45 port.

\section{\name{} Design}
\label{sec:design}
\subsection{Hardware--Software Partitioning}
\label{sec:partitioning}

Modern Wi-Fi spans two distinct timescales.
On the air, the radio must sustain \qty{4}{}--\qty{16}{\us} OFDM symbols, live-air acquisition, carrier-sense multiple access with collision avoidance (CSMA/CA) backoff, and \qty{16.0}{\us} OFDM (\qty{10.0}{\us} DSSS) SIFS turnarounds, while gigabit frame traffic quickly saturates an embedded ARM Cortex-A53 if every Ethernet packet crosses Linux.
Control-plane tasks such as association, WPA3-SAE authentication, rate adaptation, DHCPv4, and sensing DSP, by contrast, operate at millisecond timescales in software.

\begin{figure}[t]
  \centering
  \includegraphics{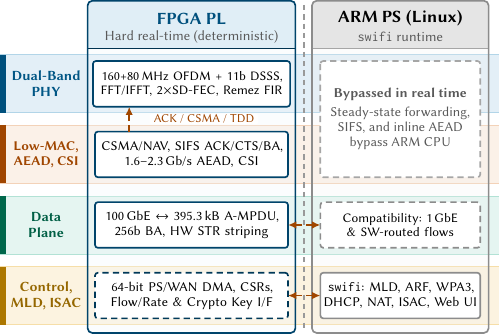}
  \caption{Hardware--software partitioning of \name{} between FPGA PL and ARM PS.}
  \label{fig:plane-partitioning}
  \Description{A two-column partitioning diagram comparing FPGA PL and ARM PS Linux over four horizontal ribbons: Dual-Band PHY, Low-MAC/AEAD/CSI, Default PL Data Plane, and Control/MLD/ISAC.}
\end{figure}

\Cref{fig:plane-partitioning} shows how \name{} splits responsibilities along this natural boundary.
Everything with hard microsecond deadlines or gigabit throughput demands (the dual-band PHY, real-time low-MAC, inline encryption, CSI tap, and primary \qty{100}{GbE} data plane) runs continuously inside FPGA PL.
ARM Linux connects over two 64-bit AXI DMAs in the \qty{250}{MHz} core clock domain: HP0 carries management frames, CSI snapshots, and \qty{1}{GbE} or software-routed traffic, while HP1 delivers non-offloaded \qty{100}{GbE} control packets (such as address resolution protocol (ARP) and DHCPv4) to Linux.

\textbf{CPU-bypass \qty{100}{GbE} PL data plane.}
Routing gigabit Wi-Fi through Linux on an embedded Cortex-A53 stalls above \qty{200}{Mb/s} due to per-packet interrupts and DDR copies.
\name{} avoids this bottleneck by closing the entire Ethernet-to-air-to-BlockAck loop inside FPGA PL for up to 64 active client flows, evicting idle entries automatically.
Downlink Ethernet frames are classified in hardware, framed into QoS MAC protocol data units (MPDUs) with aggregate MPDU (A-MPDU) delimiters and frame check sequence (FCS), and buffered in on-chip URAM rings (\qty{768}{KiB} and 512 slots per client; \qty{1.5}{MiB} across two concurrent clients).
From this ring, the aggregator packs bursts up to \qty{395.3}{kB} (\qty{386}{KiB}, 256~MPDUs) and pipelines preamble launch of the next burst behind the tail of the current transmission to minimize inter-burst gaps.
On the return path, hardware snoops incoming BlockAcks to advance a shared 256-entry MLD TX scoreboard and schedule selective retries within microseconds, while unwrapping uplink A-MPDUs up to \qty{64}{KiB} onto the \qty{100}{GbE} link.

\subsection{Multi-Generation PHY Pipeline}
\label{sec:phy-pipeline}

Supporting eight Wi-Fi PPDU formats across two concurrent radios without exhausting FPGA fabric requires sharing one parameterized baseband pipeline rather than replicating per-standard datapaths.
Inside \name{}'s compiled core, both links instantiate the same Rust operators driven by unified packet descriptors covering IEEE~802.11a/g Non-HT, 802.11n HT-MF, 802.11ax HE-SU, 802.11be EHT-MU, draft P802.11bn UHR-MU, \texttt{dRU-106}, UHR-ELR, and \qty{2.4}{GHz} 802.11b DSSS (802.11ac VHT is omitted, as modern clients negotiate HE/EHT directly).
Link~0 (\qty{5}{GHz}, \qty{160}{MS/s}) pairs $N=512$ legacy/SIG transforms with $N=2048$ data transforms across 20--\qty{160}{MHz}, while Link~1 (\qty{80}{MS/s}) pairs $N=256$ and $N=1024$ transforms for 20--\qty{80}{MHz} OFDM.
Both baseband chains attach to the RFSoC~4x2 data converters through four 601-tap equiripple Remez fractional resamplers (5:4 TX, 4:5 RX) driving an external direct-RF front-end.

\textbf{Unified transmit path and Wi-Fi~8 extensions.}
A single configurable TX chain handles legacy $K=7$ binary convolutional coding (BCC) alongside all 16 Wi-Fi~4--8 QC-LDPC codes ($L \in \{648, 1296, 1944, 3888\}$, including Wi-Fi~8 $2\times$LDPC) using exact IEEE integer rate-matching arithmetic across every bandwidth and modulation order.
Downstream, one unified mapper populates legacy and EHT/\allowbreak UHR signaling headers (with $2\times$EHT-LTF, \qty{0.8}{\us} guard interval (GI), 11-bit station identifier (\texttt{STA-ID}) tagging, and 0/8/\qty{16}{\us} packet extension) and maps BPSK through 4096-QAM onto standard 242--$2\times 996$-tone resource units (RUs).
Because resource allocation is table-driven rather than hard-wired, draft Wi-Fi~8 reliability features, including distributed \texttt{dRU-106}, $4\times 52$-tone UHR-ELR repetition, \qty{160}{MHz} preamble puncturing, dynamic sub-band operation, and 0--\qty{15}{dB} Co-SR power backoff, reuse the exact same modulation and IFFT datapath.

\textbf{Real-time OFDM receiver and hardened SD-FEC.}
Meeting \qty{250}{MHz} closure and \qty{16.0}{\us} SIFS turnaround at \qty{160}{MHz} places tight constraints on the receiver front-end and FEC boundary.
During local transmissions, a calibrated blanking gate mutes each link's ADC input through RF front-end ringdown while Link~0 concurrently tracks 8-subchannel energy for NPCA.
Once unblanked, continuous Schmidl--Cox detection and two-bank L-LTF synchronization estimate timing and carrier offset before cyclic-prefix removal and FFT processing.
Split demodulators then perform polar CORDIC channel estimation under \qty{48}{dB} digital automatic gain control (AGC), track residual phase and sampling-clock drift across pilots, and compute divide-free maximum-ratio combining soft log-likelihood ratios (LLRs) up to 4096-QAM.
To keep LDPC decoding off the turnaround critical path, an $O(1)$-codeword cut-through dematcher streams LLRs directly into two hardened \qty{500}{MHz} SD-FEC blocks~\cite{online:sdfec_pg256} pre-loaded with all 16 QC-LDPC matrices, while a lightweight post-processor handles sliding Viterbi decoding for BCC/SIG headers, live-air EHT/\allowbreak UHR format detection, and uplink A-MPDU FCS checks.

\textbf{Interference-resilient 802.11b DSSS receiver.}
Commercial Wi-Fi clients still issue \qty{1}{Mb/s} IEEE~802.11b probe requests on \qty{2.4}{GHz} during initial discovery, yet naive Barker-11 correlators can generate frequent false detections in crowded ISM bands and monopolize the receiver.
Link~1 addresses this by decimating its \qty{80}{MS/s} stream $4\times$ into an integral-image Barker-11 matched filter guarded by multi-stage qualification: clear channel assessment (CCA) energy squelch, a $>3.33\times$ peak-to-mean threshold, and $\pm 1$-bin phase stability checks.
Qualified frames proceed through carrier/clock tracking and 1 and \qty{2}{Mb/s} DBPSK/\allowbreak DQPSK decoding into an FCS-gated \qty{4}{KiB} buffer paired with a streaming \qty{1}{Mb/s} SIFS ACK generator that reliably meets the \qty{10.0}{\us} DSSS turnaround budget.

\subsection{Real-Time Low-MAC, MLO, and Inline Encryption}
\label{sec:low-mac}

\textbf{Hardware CSMA/CA, virtual NAV, and SIFS arbitration.}
Each link's time-division duplexing (TDD) controller enforces deterministic hardware CSMA/CA (16-bit Galois linear-feedback shift register (LFSR) backoff, DCF interframe space (DIFS) for bulk traffic, and PCF interframe space (PIFS) for low-latency preemptive bursts), narrows channel width to \qty{20}{MHz} upon an active PIFS refusal, and tracks virtual network allocation vector (NAV) from decoded Duration/\allowbreak ID fields.
Immediately after a downlink burst, a post-TX listen window stays unblanked to capture the client's ACK or BA and closes as soon as the reply completes.
Three-tier priority arbitration dispatches autonomous SIFS replies strictly ahead of preemptive and bulk frames, compensating for RFDC and FIR round-trip group delay so on-air replies land at \qty{16.0}{\us} (\qty{5}{GHz} OFDM; \qty{10.0}{\us} DSSS, and \qty{10.0}{\us} plus \qty{6.0}{\us} signal extension for \qty{2.4}{GHz} OFDM).
From a persistent per-transmitter, per-traffic-identifier (\texttt{TA}, \texttt{TID}) scoreboard, hardware emits normal ACKs, clear-to-send (CTS) replies, and 32/56-byte compressed BAs both right after uplink A-MPDUs and upon BlockAck request (BAR) polls, with lone-ACK and canceled-frame recovery preventing spurious timeouts under bidirectional TCP.

\begin{figure}[t]
  \centering
  \includegraphics{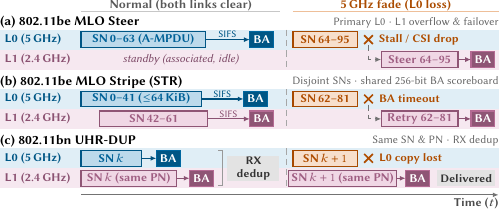}
  \vspace{-5pt}
  \caption{\name{} downlink MLO policies under normal operation and \qty{5}{GHz} fade.}
  \label{fig:mlo-wifi8}
  \Description{Three-panel downlink timeline comparing normal operation on the left and a 5 GHz Link 0 fade on the right across Link 0 (5 GHz) and Link 1 (2.4 GHz) channels. Panel (a) shows 802.11be MLO Steer prioritizing Link 0 (SN 0 to 63) with Link 1 available for overflow or handover, then steering SN 64 to 95 to Link 1 upon a Link 0 stall or CSI drop. Panel (b) shows 802.11be MLO Stripe (STR) transmitting disjoint SN 0 to 41 (at most 64 KiB) on Link 0 and SN 42 to 61 concurrently on Link 1 under normal conditions, then recovering faded Link 0 burst SN 62 to 81 via a BlockAck timeout and cross-link retry on Link 1 over the shared 256-bit BA scoreboard. Panel (c) shows 802.11bn UHR-DUP mirroring SN k with the same PN on both links with receiver-side duplicate suppression under normal conditions, then delivering SN k+1 through Link 1 without waiting for Link 0 recovery when the Link 0 copy is lost.}
\end{figure}

\textbf{Dual-band MLO policies and hardware deduplication.}
\Cref{fig:mlo-wifi8} contrasts the three dual-band downlink policies unified inside \name{}'s PL dispatcher.
In \emph{802.11be MLO Steer} (\cref{fig:mlo-wifi8}(a)), traffic prioritizes the faster \qty{5}{GHz} link while \qty{2.4}{GHz} remains associated for opportunistic overflow when awake and assumes full delivery upon a \qty{5}{GHz} stall or CSI drop.
In \emph{802.11be MLO Stripe} (\cref{fig:mlo-wifi8}(b)), both links transmit disjoint sequence numbers concurrently for aggregate throughput, relying on a shared 256-bit MLD scoreboard to retry unacknowledged Link~0 frames over Link~1.
In \emph{802.11bn UHR-DUP} (\cref{fig:mlo-wifi8}(c)), hardware mirrors in-flight frames from the shared URAM scoreboard across both bands using the same sequence and packet numbers (PN): up to Link~1's \qty{20}{MHz} capacity every frame is duplicated across both radios, while at higher rates Link~0 advances freely on BlockAcks and Link~1 opportunistically mirrors unacknowledged in-flight frames without stalling \qty{5}{GHz}; normal arrivals are deduplicated at the receiver, while a \qty{5}{GHz} fade delivers through Link~1 without waiting for Link~0 retransmission.
On uplink, a packet-boundary-aligned merger arbitrates Link~0 OFDM, Link~1 OFDM, and Link~1 DSSS into a per-(\texttt{TA}, \texttt{TID}) 64-entry hardware RX sliding-window deduplicator that suppresses duplicate UHR-DUP frames at wire speed.

\textbf{Per-link line-rate cut-through inline encryption.}
Encrypting multi-hundred-kilobyte A-MPDUs in store-and-forward fashion adds tens of microseconds of idle airtime per burst and erodes gigabit throughput.
\name{} eliminates this penalty by streaming FIPS~197~\cite{std:fips197} \texttt{AES-128-CCMP}~\cite{std:nist80038c} and \texttt{AES-256-GCMP}~\cite{std:nist80038d} cut-through across six shared operators supporting 48-bit monotonic PN replay protection and in-band key updates.
Pipelined by \siderix{} to one AES round per cycle with overlapped inter-block dataflow, an interleaved CTR/CBC-MAC loop and a 16-bit/cycle GF($2^{128}$) GHASH unit (9~cycles per 128-bit block, \qty{3.56}{Gb/s}) sustain \qty{1.60}{Gb/s} (\texttt{AES-128-CCMP}) and \qty{2.29}{Gb/s} (\texttt{AES-256-GCMP}) at \qty{250}{MHz}, outpacing the \qty{160}{MHz} 1-SS MCS~13 PHY ceiling (\qty{1.44}{Gb/s}) on both cipher suites and exceeding the combined \qty{2.16}{Gb/s} dual-band STR ceiling with \texttt{GCMP}.
Downlink frames encrypt once ahead of UHR-DUP fan-out while PHY transmission overlaps behind the first subframe, and uplink decryption executes strictly off the SIFS ACK critical path.

\subsection{CSI Export and Wireless Sensing}
\label{sec:isac}

Supporting IEEE~802.11bf wireless sensing alongside gigabit communications introduces a direct hardware contention problem.
Extracting wideband channel estimates (up to 1,992 subcarriers at \qty{160}{MHz}) at packet rate generates substantial metadata traffic; if sensing software or host DMA ever backpressures the receiver, it will stall demodulation, miss \qty{16.0}{\us} SIFS replies, and collapse link throughput.
At the same time, commercial NIC toolkits typically strip timing metadata or pause normal traffic during dedicated sounding bursts, preventing continuous sensing on live user flows.

\textbf{Zero-backpressure hardware CSI tap.}
\name{} resolves this tension by decoupling sensing from data delivery at the demodulator output.
As each of the four OFDM demodulators finishes channel estimation, it mirrors the ascending-order subcarrier estimates $H[k]$ (52--1,992 tones) together with a \qty{4}{ns} hardware timestamp, carrier and sampling-clock offset estimates, and received signal strength indicator (RSSI) into a dedicated non-blocking collector.
This collector sits strictly below received data frames in DMA arbitration priority: whenever the host falls behind during a gigabit burst, hardware silently drops excess CSI snapshots inside PL rather than stalling reception or SIFS turnaround.

\textbf{On-device sensing DSP and closed-loop steering.}
In user space, \texttt{swifi} turns raw hardware snapshots into physical-layer sensing metrics directly on the ARM Cortex-A53 without external DSP libraries.
The pipeline first sanitizes residual carrier and timing phase across subcarriers, then computes Hann-windowed CIR to resolve multipath delays and 64-frame clutter-subtracted micro-Doppler spectrograms to track human motion and respiration (\qtyrange{0.1}{0.6}{Hz}).
Because sensing shares the same process as the high-MAC, \name{} supports three operating modes seamlessly: passive opportunistic sensing over live user traffic, active periodic QoS-Null sounding when links are idle, and proactive MLO steering that monitors CSI fades to shift traffic off \qty{5}{GHz} before blockage stalls the link.

\subsection{High-MAC and System Runtime}
\label{sec:swifi-runtime}

\textbf{User-space Rust high-MAC.}
A design built on Linux \texttt{mac80211}/\allowbreak\texttt{hostapd} assumes host-owned \texttt{sk\_buff} queues, kernel-scheduled aggregation, and out-of-tree drivers that conflict with a hardware-offloaded data plane.
\name{} instead compiles its entire control plane into one \qty{3.1}{MB} statically linked user-space Rust binary (\texttt{swifi}) on the embedded ARM Cortex-A53.
This user-space boundary eliminates kernel-driver coupling, exposes pre-standard Wi-Fi~8 (UHR-DUP, NPCA, Co-SR, \texttt{dRU-106}) and IEEE~802.11bf CSI controls through one versioned application binary interface (ABI), and runs the exact high-MAC state machine unchanged against both live FPGA hardware and an 84-scenario host closed-loop simulator.
Linux netfilter remains the NAT authority: \texttt{swifi} passively observes translated headers across the LAN TAP and \texttt{wan100g} rings to install and evict PL flows without querying kernel conntrack tables.

\textbf{Adapting Wi-Fi MAC and wireless-TCP controls to PL offload.}
While bypassing \texttt{mac80211}'s kernel datapath, \texttt{swifi} adapts three proven Wi-Fi MAC and wireless-TCP principles directly to hardware offload:
(1)~\emph{Local MAC automatic repeat request (ARQ) and lossless TID handoff}: following local link-layer recovery~\cite{balakrishnan1997tcp} so transient RF loss does not trigger spurious TCP congestion halving, the PL executes selective 256-bit BA retries within microseconds while \texttt{swifi} isolates non-offloaded frames onto \texttt{TID~6} whenever PL owns \texttt{TID~0}, atomically re-anchoring sequence numbers on flush;
(2)~\emph{Airtime-bounded aggregation and head-of-line-free MLO pacing}: adapting \texttt{mac80211}'s airtime queue limits (AQL) and airtime-fair scheduling~\cite{hoilandjorgensen2017ending}, \texttt{swifi} caps single-link TCP bursts to \qty{3.0}{ms} of airtime (preserving full \qty{395.3}{kB} bursts at high-MCS \qty{160}{MHz} and for UDP) so downlink data and uplink TCP ACKs alternate without channel starvation~\cite{pilosof2003fairness}, and bounds Link~0 bursts under dual-band STR striping to the shared \qty{64}{KiB} TX dispatch first-in, first-out buffer (FIFO) to prevent head-of-line blocking of Link~1; and
(3)~\emph{Per-link BA automatic rate fallback (ARF) and MLD control}: replacing software TX-status rate tables with closed-loop BA rate adaptation across both Link~0 and standalone or striped Link~1, paired with dual-band beacons, strict per-link EHT/\allowbreak UHR capability negotiation, 256-entry BlockAck session setup (ADDBA), Beacon traffic indication map (TIM) wake, and stall-protected rate step-down.

\textbf{Security, DHCP, and management runtime.}
The same binary handles WPA2/WPA3-SAE authentication (NIST P-256/\allowbreak P-384 hash-to-element (H2E), MLO link-vs-MLD additional authenticated data (AAD) resolution, and 802.11w protected management frames (PMF)~\cite{std:wpa3}), serves RFC~2131 DHCPv4 leases natively, and exposes a local dashboard backed by an Open\-API~3.0 REST interface and server-sent events (SSE) telemetry stream (\cref{app:dashboard}) for live radio, 8-subchannel CCA/\allowbreak LDPC, and IEEE~802.11bf sensing telemetry.

\section{Implementation}
\label{sec:implementation}
\subsection{\siderix{} Compilation and SoC Integration}
\label{sec:rapid-siderix}

Hand-writing a dual-band Wi-Fi~8 RTL fabric or stitching isolated HLS kernels with manual glue logic makes full-stack iteration fragile and slow.
\name{} instead expresses its entire real-time FPGA datapath in Rust and compiles it with \siderix{}~\cite{online:siderix} (\cref{app:siderix}).
One persistent dataflow graph captures both concurrent RF links (OFDM and Link~1 DSSS), low-MAC timing, the \qty{100}{GbE} hardware data plane, cut-through inline encryption, MLD deduplication, and non-blocking CSI export, emitting a single unified RTL IP with no hand-written protocol Verilog.
Attribute-declared fixed-point contracts (16-bit saturating IQ samples, 18-bit convergent-rounded FFT bins, and 6-bit LLRs) govern numeric precision consistently from simulation through synthesis.

\textbf{Vendor IP registration and declarative SoC assembly.}
Rather than re-implementing hardened or vendor-tuned DSP blocks, \name{} registers AMD streaming FFT/IFFT cores ($N=256$--$2048$)~\cite{online:amd_ip_xfft} with \siderix{} as external operators carrying explicit port timing, resource profiles, and bit-exact Rust reference models.
This lets the compiler co-schedule vendor transforms directly alongside Rust processes.
A declarative board specification then generates the Vivado~2025.2~\cite{online:vivado} project and timing constraints, wiring the compiled PHY/MAC IP to the FFT/IFFT cores, two hardened SD-FEC blocks, \qty{100}{GbE} CMAC with RS-FEC, dual 64-bit AXI DMAs, four 601-tap fractional FIR resamplers, an AXI-Lite control interconnect, an I\textsuperscript{2}C controller for optional \qty{10}{MHz} ClockMatrix or GPS-disciplined oscillator (GPSDO) synchronization, and the RFDC.
On the external direct-RF front-end, out-of-band images and harmonics are suppressed with cascaded bandpass filters on \qty{2.4}{GHz} (a \qty{2450}{MHz} ISM filter~\cite{online:bpf2450} plus Mini-Circuits \texttt{VBF-2435+}~\cite{online:vbf2435}) and \qty{5}{GHz} (Mini-Circuits \texttt{VHF-4600+}~\cite{online:vhf4600} and \texttt{VLF-5500+}~\cite{online:vlf5500}) driving standard \qty{50}{\ohm} dual-band antennas~\cite{online:vert2450}.

\textbf{Four-level hardware verification with \siderix{}.}
Because hardware and reference models share one Rust source, every operator and the full persistent graph pass four automated checks prior to synthesis: native Rust algorithmic verification against \textsc{Matlab}~R2026b~\cite{online:matlab_wlan} and OpenSSL (L1), quantized kernel intermediate representation (IR) simulation enforcing the declared fixed-point contracts (L2), cycle-accurate schedule verification (L3), and real-IP Verilator and Vivado~2025.2 XSim co-simulation with vendor FFT/IFFT and hardened SD-FEC models (L4).

\subsection{Standalone System Runtime}
\label{sec:deployment}

On the RFSoC~4x2 ARM Cortex-A53, the complete control plane ships as a single \qty{3.1}{MB} statically linked \texttt{aarch64-musl} Rust binary (\texttt{swifi}) with zero OpenSSL or external C library dependencies.
At startup, \texttt{swifi} checks FPGA bitstream integrity via a SHA-256 digest preflight, calibrates both direct-RF tiles~\cite{zhao2026soru}, allocates coherent DMA rings for the PS and WAN interfaces, installs active client flows into the PL data plane, serves DHCPv4 leases, and routes NAT traffic over either \qty{100}{GbE} QSFP28 or the onboard \qty{1}{GbE} RJ45 port.
The same binary also embeds an offline synthetic multipath emulation mode, a scriptable REST CLI, and on-device microbenchmarks.

\section{Evaluation}
\label{sec:evaluation}
We evaluate \name{} end-to-end across \siderix{}'s verification and hardware deployment flow:
(1)~algorithmic PHY compliance against \textsc{Matlab}~R2026b golden waveforms (\cref{sec:eval-matlab});
(2)~cycle-accurate RTL co-simulation in Verilator and Vivado~2025.2 XSim (\cref{sec:eval-sim});
(3)~RFSoC~4x2 post-route utilization, timing, and embedded runtime microbenchmarks (\cref{sec:eval-rfsoc}); and
(4)~live over-the-air throughput, latency, MLO failover, and ISAC against a commercial Wi-Fi~7 smartphone (\cref{sec:eval-ota}).

\subsection{PHY Golden-Vector Verification}
\label{sec:eval-matlab}

Because \name{}'s hardware specification is executable Rust, L1 simulation verifies the exact operators against 13 golden waveforms from \textsc{Matlab}~R2026b WLAN Toolbox~26.2~\cite{online:matlab_wlan} and AMD's SD-FEC C model before synthesis (\cref{tab:matlab-evm}).
\siderix{} then enforces the declared fixed-point contracts in L2 IR simulation and preserves bit-exact parity through L3 scheduling and L4 RTL co-simulation.
Across the \qty{20}{MHz} reference waveforms spanning EHT-MU (up to 4096-QAM MCS~13), UHR-MU ($2\times$LDPC, $L=3888$), \texttt{dRU-106}, and UHR-ELR, \name{} delivers \qty{-72.38}{} to \qty{-68.07}{dB} digital TX EVM and bit-exact decoding in 1--2 hardened SD-FEC iterations, leaving over \qty{30}{dB} of digital headroom below IEEE~802.11be's \qty{-38}{dB} 4096-QAM limit.
Across \qty{160}{MHz} MCS~8--13 (\qty{0.8}{\us} GI), digital TX EVM stays between \qty{-66.0}{} and \qty{-57.1}{dB} (over \qty{19}{dB} digital headroom) with zero clipping, all 16 QC-LDPC codes match hardened SD-FEC bit-for-bit, and both \texttt{AES-128-CCMP} and \texttt{AES-256-GCMP} match OpenSSL byte-for-byte.

\begin{table}[t]
  \centering
  \caption{PHY simulation verification against 13 \textsc{Matlab}~R2026b WLAN Toolbox golden waveforms.}
  \label{tab:matlab-evm}
  \scriptsize
  \setlength{\tabcolsep}{2.5pt}
  \renewcommand{\arraystretch}{1.08}
  \begin{tabularx}{\columnwidth}{l>{\raggedright\arraybackslash}Xrr}
    \toprule
    \textbf{Standard / Mode} & \textbf{Verified Features} & \textbf{TX EVM (dB)} & \textbf{Iters} \\
    \midrule
    \rowcolor{black!5}802.11be EHT-MU & 242-RU, BPSK--4096-QAM, & \num{-71.24} to \num{-68.07} & 1--2 \\
    \rowcolor{black!5}\quad (MCS 0, 4, 7, 11, 13) & LDPC $L=648/1296/1944$ & & \\
    P802.11bn UHR-MU & $2\times$LDPC ($L=3888$), & \num{-72.38} to \num{-68.90} & 1--2 \\
    \quad (MCS 7, 13, 17, 19, 20, 23) & 242-RU, extra MCS & & \\
    \rowcolor{black!5}P802.11bn UHR-TB & 106-tone dRU (\texttt{DBW20}), & \num{-70.48} & 2 \\
    \rowcolor{black!5}\quad dRU-106 (MCS 4) & trigger-based rate match & & \\
    P802.11bn UHR-ELR & $4\times 52$-tone repetition, & \num{-70.12} to \num{-69.85} & 2 \\
    \quad (MCS 1, data/mark) & ELR-Mark, LDPC & & \\
    \rowcolor{black!5}802.11a/g Non-HT & OFDM, L-SIG, RL-SIG, & bit-exact & N/A \\
    \rowcolor{black!5}\quad \& Pre-EHT/UHR SIG & U-SIG, EHT/UHR-SIG & & \\
    \bottomrule
  \end{tabularx}
\end{table}

\subsection{Cycle-Accurate RTL Verification}
\label{sec:eval-sim}

Following \siderix{}'s four-level verification flow (\cref{sec:rapid-siderix}), L3 schedule verification and L4 RTL co-simulation check the compiled PHY/MAC RTL alongside real AMD FFT/IFFT ($N=256$--$2048$) and two \qty{500}{MHz} SD-FEC models in both Verilator~5.020 and Vivado~2025.2 XSim ($\Delta=0$ clock-cycle parity against the \siderix{} schedule, \cref{tab:rtl-sim}).
All 40/40 isolated real-IP XSim tests pass with zero byte errors and on-time SIFS turnaround, spanning every legacy and Wi-Fi~8 PHY mode, CSMA/NAV timing, hardened 802.11b DSSS (zero false triggers under additive white Gaussian noise (AWGN) and continuous-wave interference), dual-band STR and UHR-DUP deduplication, inline encryption, and concurrent CSI capture.

\begin{table*}[t]
  \centering
  \caption{Cycle-accurate RTL co-verification under \siderix{}'s L3/L4 flow in Verilator and Vivado~2025.2 XSim (baseband SIFS budgets precede calibrated RFDC/FIR delay to hit \qty{16.0}{\us} on air).}
  \label{tab:rtl-sim}
  \scriptsize
  \setlength{\tabcolsep}{3.0pt}
  \renewcommand{\arraystretch}{1.06}
  \begin{tabularx}{\textwidth}{l>{\raggedright\arraybackslash}p{0.34\textwidth}>{\raggedright\arraybackslash}X}
    \toprule
    \textbf{RTL Verification Suite} & \textbf{Scope / Workloads} & \textbf{Verified Outcome} \\
    \midrule
    \rowcolor{black!5}Isolated Real-IP XSim (40/40) & 802.11a/b/g/n/ax/be + UHR (20--\qty{160}{MHz}), CSMA, DSSS, CSI & 40/40 passed (0 byte err, 0 underflow, baseband SIFS \qtyrange{10.19}{14.98}{\us} Non-HT) \\
    Coupled PL Data Plane & \qty{197.6}{kB} (128-MPDU) wrap, 256-bit BA 4-hole retry, dual-link STR failover, HW UHR-DUP mirroring, \qty{202.8}{kB} encrypted TX & 10/10 passed in real-\texttt{URAM288} XSim (exact retries 606~clock cycles after BA; STR failover and PL UHR-DUP bit-exact) \\
    \rowcolor{black!5}A-MPDU & \qty{2}{kB}--\qty{59}{kB} aggregation + \qty{160}{MHz} MCS~8--13 & 15/15 passed (0 bit err across MCS~8--13 + Link~1 \qty{80}{MHz} MCS~9/11) \\
    Full-Stack Cut-Through Crypto & Bidirectional DL/UL open vs.\ \texttt{AES-128-CCMP} (40 MPDUs / \qty{61.8}{kB}), store-and-forward vs.\ cut-through pipelined AEAD & Passed (all baseband SIFS on-time \num{3407}--\num{3428}~clock cycles, \qtyrange{13.63}{13.71}{\us} at \qty{250}{MHz}; DL open/CCMP: \qty{0.266}{}/\qty{0.264}{B/cycle} [49.2\% CCMP gain]; UL: \qty{0.350}{}/\qty{0.342}{B/cycle} [71.9\% gain]) \\
    \bottomrule
  \end{tabularx}
\end{table*}

Coupled bidirectional simulation isolates the benefit of cut-through pipelined encryption over store-and-forward framing.
Downlink \texttt{AES-128-CCMP} throughput increases by 49.2\%, narrowing the gap between open and encrypted traffic from $-14.1\%$ to just $-0.8\%$ (\qty{0.266}{} vs.\ \qty{0.264}{B/cycle}).
On uplink, cut-through decryption raises \texttt{CCMP} throughput by 71.9\% and cuts the post-air decryption tail by 70.2\%, leaving only \qty{11}{\us} of post-air decryption tail across a 40-MPDU (\qty{61.8}{kB}) burst.

\subsection{FPGA Utilization and Timing}
\label{sec:eval-rfsoc}

\begin{figure*}[t]
  \centering
  \includegraphics[width=\textwidth]{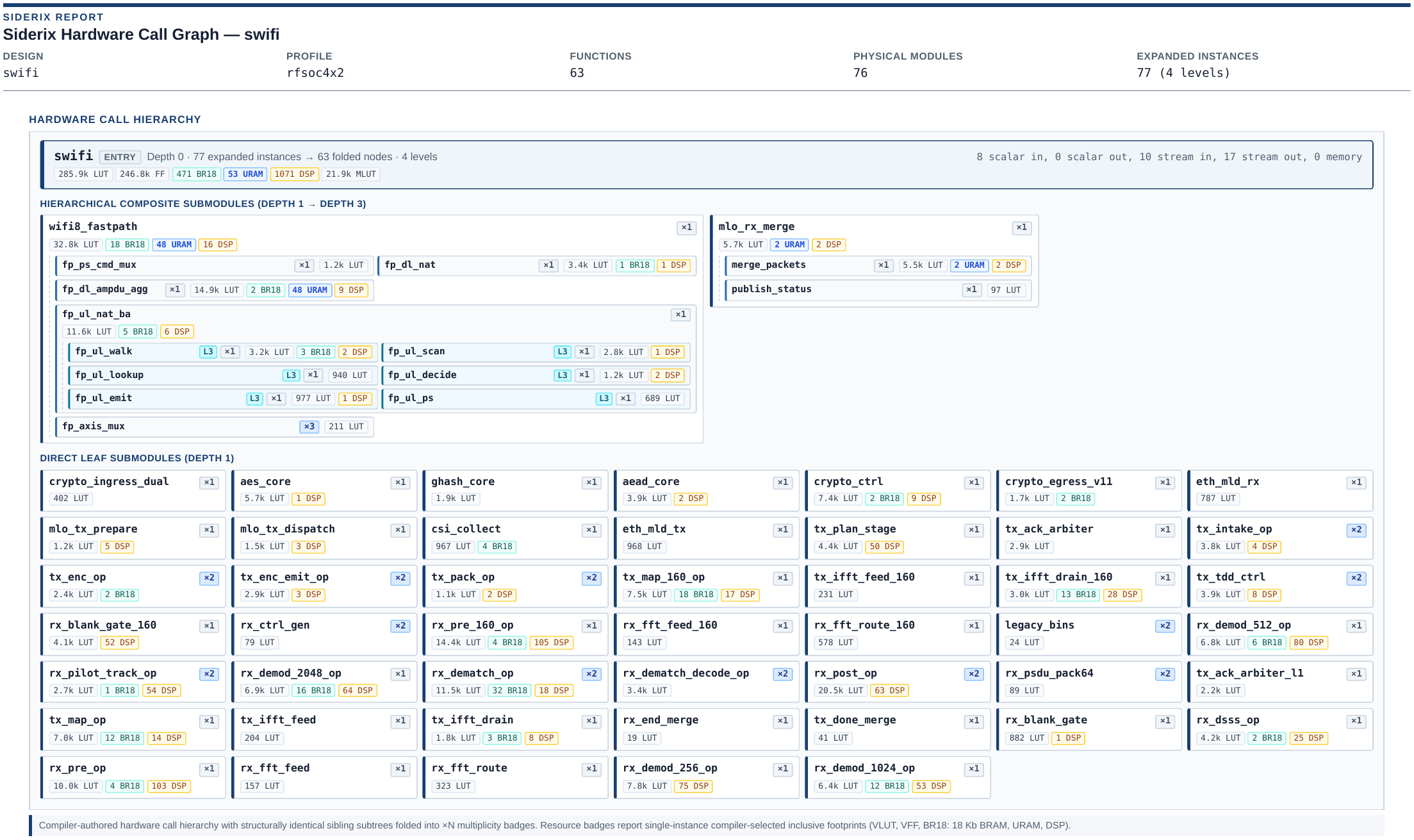}
  \caption{Pre-synthesis hardware call graph and resource estimates of \texttt{swifi} emitted by \siderix{} (63 functions, 76 modules, 77 instances across depth~0--3).}
  \label{fig:call-graph}
  \Description{Native Siderix compiler report exported to vector PDF showing the four-level hardware call graph of swifi (63 functions, 76 physical modules, 77 expanded instances folded into 63 nodes across depth 0 to 3). The top entry card reports 285.9k LUT, 246.8k FF, 471 BR18, 53 URAM, 1071 DSP, and 21.9k MLUT. Underneath, two hierarchical composite submodules expand recursively (wifi8_fastpath reaching depth 3 with 48 URAM and mlo_rx_merge with 2 URAM), followed by the grid of direct depth-1 leaf submodules covering inline encryption, MLO dispatch, CSI collection, and dual-link TX/RX OFDM and DSSS operators.}
\end{figure*}

\Cref{tab:rfsoc-signoff} reports Vivado~2025.2 post-route utilization and \qty{250}{MHz} timing for the complete \name{} SoC on AMD RFSoC~4x2 (\texttt{xczu48dr-ffvg1517-2-e}).
The design closes \qty{250}{MHz} timing with zero design-rule check (DRC) or unsafe clock-domain crossing (CDC) violations while leaving over 37\% of configurable logic block (CLB) LUTs, 60\% of DSP slices and block RAM (BRAM) tiles, and 31\% of URAM free on-chip.

\begin{table}[t]
  \centering
  \caption{Post-route utilization and \qty{250}{MHz} timing on RFSoC~4x2 (\texttt{xczu48dr-2}).}
  \label{tab:rfsoc-signoff}
  \scriptsize
  \setlength{\tabcolsep}{2.8pt}
  \renewcommand{\arraystretch}{1.06}
  \begin{tabularx}{\columnwidth}{Xrr}
    \toprule
    \textbf{Resource / Metric (Avail.)} & \textbf{\siderix{} Core} & \textbf{Full SoC} \\
    \midrule
    \rowcolor{black!5}CLB LUTs (\num{425280}) & \num{233273} (54.9\%) & \num{266907} (62.8\%) \\
    CLB FFs (\num{850560}) & \num{210101} (24.7\%) & \num{272018} (32.0\%) \\
    \rowcolor{black!5}BRAM Tiles (\num{1080}) & 234.5 (21.7\%) & 422.0 (39.1\%) \\
    \texttt{URAM288} (80) & 53 (66.3\%) & 55 (68.8\%) \\
    \rowcolor{black!5}\texttt{DSP48E2} (\num{4272}) & \num{1032} (24.2\%) & \num{1650} (38.6\%) \\
    Hardened SD-FEC (8) & -- & 2 (25.0\%) \\
    \midrule
    \rowcolor{black!5}\qty{250}{MHz} WNS / WHS & \multicolumn{2}{r}{\qty{+0.023}{ns} / \qty{+0.010}{ns} (\num{918877} endpoints)} \\
    DRC Errors / Unsafe CDC & \multicolumn{2}{r}{0 / 0} \\
    \bottomrule
  \end{tabularx}
\end{table}

\Cref{fig:call-graph} illustrates the four-level hardware call graph emitted by \siderix{} from the single Rust entry point (63 functions, 76 physical modules, and 77 call instances), showing how shared engines and per-link operators map cleanly to pre-synthesis resource budgets.
On the embedded Cortex-A53, \texttt{swifi} sustains \qty{1063.1}{Mb/s} CRC-32 FCS, \qty{479.8}{Mb/s} \qty{8}{kB} A-MPDU framing, \num{3539.2}~FPS CIR processing (256 tones), \num{129.2}~FPS 64-frame micro-Doppler, and \num{73.5}~handshakes/s WPA3-SAE P-256 H2E.

\subsection{Over-the-Air Evaluation}
\label{sec:eval-ota}

We evaluate \name{} live over the air under line-of-sight (LOS) and deep non-line-of-sight (NLOS) conditions inside an RF anechoic chamber (\cref{app:regulatory}) on RFSoC~4x2 against an unmodified commercial OnePlus~13 Wi-Fi~7 smartphone~\cite{device:oneplus13} (Qualcomm FastConnect~7900~\cite{device:fastconnect7900}, Android~15), with an NVIDIA Jetson AGX Orin attached over \qty{100}{GbE} QSFP28 as the WAN endpoint.
All \name{} over-the-air measurements below run on the single RFSoC~4x2 bitstream from \cref{tab:rfsoc-signoff}; across \qty{69.3}{min} of continuous single-boot operation (\qty{75.6}{GB} over-the-air data, 48.2~million \qty{100}{GbE} frames, and \num{4688} offloaded flows), the system recorded zero DMA, MIC, or stall errors.

\textbf{Hardware PL offload vs.\ PS software routing.}
Offloading steady-state packet forwarding to FPGA PL removes the embedded CPU data-plane bottleneck.
Under PS software routing, the Cortex-A53 saturates and caps \qty{160}{MHz} WPA3 throughput at \qty{201.0}{Mb/s} DL UDP, \qty{136.5}{Mb/s} DL TCP (\texttt{-P 4}), \qty{144.1}{Mb/s} UL UDP, and \qty{131.4}{Mb/s} UL TCP (\texttt{-P 1}).
Switching to the PL data plane lifts \qty{160}{MHz} WPA3 performance by 5.6$\times$ on DL UDP (\qty{1125.6}{Mb/s}), 4.8$\times$ on DL TCP (\qty{660.8}{Mb/s} \texttt{-P 4}; \qty{667.3}{Mb/s} \texttt{-P 1}), 2.5$\times$ on UL UDP (\qty{365.8}{Mb/s}), and 2.3$\times$ on UL TCP (\qty{296.9}{Mb/s} \texttt{-P 4}), while keeping total ARM CPU usage (management, telemetry, and sensing DSP) below 39\% of the quad-core processor during gigabit forwarding.

\begin{figure}[t]
  \centering
  \sffamily\scriptsize\includegraphics{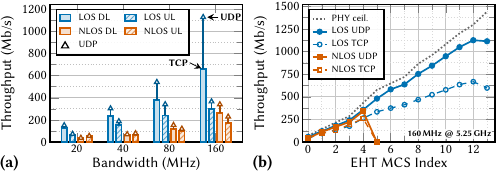}
  \vspace{-6pt}
  \caption{Over-the-air \qty{5}{GHz} WPA3 throughput (TCP bars, UDP triangles; LOS vs.\ NLOS): (a)~bandwidth (\texttt{-P 4} TCP) and (b)~\qty{160}{MHz} MCS scaling (\texttt{-P 1} TCP).}
  \label{fig:eval-throughput}
  \Description{Two-panel single-column PGFPlots figure showing live commercial OnePlus 13 single-link 5 GHz WPA3 throughput across LOS (blue) and deep NLOS (red, -83 to -86 dBm phone RSSI): panel (a) compares LOS blue bars (solid DL, hatched UL) across 20, 40, 80, and 160 MHz (DL TCP -P 4 from 124.9 to 660.8 Mb/s, DL UDP from 151.5 to 1125.6 Mb/s, UL TCP -P 4 from 64.4 to 296.9 Mb/s, UL UDP from 73.5 to 365.8 Mb/s) against NLOS red bars (solid DL, hatched UL; DL TCP 35.4, 69.9, 120.7, 261.8 Mb/s; DL UDP 38.1, 70.7, 153.5, 339.4 Mb/s; UL TCP 53.2, 66.5, 100.2, 173.9 Mb/s; UL UDP 55.5, 78.8, 119.9, 228.7 Mb/s); panel (b) plots 160 MHz 1-SS EHT MCS 0 through 13 for LOS (UDP 58.6 to 1125.6 Mb/s at 4096-QAM MCS 12 and 1114.0 Mb/s at MCS 13; TCP -P 1 43.7 to 667.3 Mb/s at MCS 12 and 598.0 Mb/s at MCS 13) and NLOS (tracking LOS through MCS 4 at 339.4 Mb/s UDP and 260.6 Mb/s TCP before hitting the SNR cliff at MCS 5) against the dotted 1-SS PHY ceiling.}
\end{figure}

\textbf{Sustained gigabit WPA3 throughput, channel scaling, and latency.}
Combining \qty{395.3}{kB} aggregation, pipelined burst staging, and cut-through inline encryption pushes sustained 10\,s \qty{160}{MHz} 1-SS 4096-QAM WPA3 downlink to \qty{1125.6}{Mb/s} at MCS~12 (86.8\% of the \qty{1297.1}{Mb/s} PHY ceiling) and \qty{1114.0}{Mb/s} at MCS~13 (matching unforced ARF), within 0.7\% of open-network runs.
Keeping Link~0's digital quadrature modulator correction (QMC) gain in the front-end linear region is critical at 4096-QAM, sustaining \qty{1.11}{Gb/s} at MCS~13 without power amplifier compression.
TCP downlink reaches \qty{667.3}{Mb/s} (\texttt{-P 1}; \qty{660.8}{Mb/s} \texttt{-P 4}), while \qty{64}{KiB} uplink aggregation sustains \qty{439.2}{Mb/s} open (\qty{365.8}{Mb/s} WPA3) UDP at zero loss.
Across \qty{20}{}--\qty{160}{MHz} (\cref{fig:eval-throughput}(a)), LOS throughput scales nearly linearly with bandwidth (7.4$\times$ UDP, 5.3$\times$ TCP) and smoothly across all modulation orders through 4096-QAM MCS~13 (\cref{fig:eval-throughput}(b)).

\begin{figure}[t]
  \centering
  \sffamily\scriptsize\includegraphics{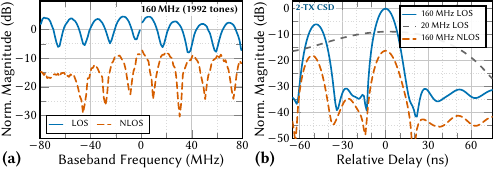}
  \vspace{-6pt}
  \caption{Concurrent IEEE~802.11bf ISAC (\qty{160}{MHz}): (a)~channel frequency response (CFR) and (b)~CIR delay profile.}
  \label{fig:eval-isac}
  \Description{Two-panel single-column PGFPlots figure showing normalized magnitude in dB: panel (a) plots per-subcarrier CFR magnitude across -80 to +80 MHz (1992 active tones, 128 plotted points) normalized to the 160 MHz LOS mean (0 dB), comparing measured 160 MHz LOS (20.6 MHz comb ripple from OnePlus 13 2-TX antenna -50 ns cyclic shift diversity, 3.2 dB std) against AGC-compensated measured 160 MHz NLOS (-15.0 dB mean relative to LOS, 5.23 dB std with deep frequency-selective notches to -30.4 dB at +30.5 MHz and -29.2 dB at -45.8 MHz); panel (b) compares phase-sanitized CIR delay profiles from -65 to +75 ns normalized to the 160 MHz LOS peak (0 dB), showing 160 MHz LOS resolving both the 0 ns direct path (9.5 ns 3-dB mainlobe) and -48.4 ns (-6.0 dB) 2-TX CSD peak down to -33.2 dB median floor, the Parseval-normalized 20 MHz LOS slice (-8.9 dB peak, 70.9 ns mainlobe), and Parseval-scaled 160 MHz NLOS inside the RF anechoic chamber peaking at -16.2 dB (10.8 ns mainlobe without long-ToF echoes), with a -51.6 ns (-18.1 dB) secondary path, a -25.8 ns (-34.7 dB) local multipath cluster, and a -43.5 dB diffuse floor.}
\end{figure}

Under deep NLOS (\qty{25}{}--\qty{30}{dB} below LOS at \qty{5}{GHz}), \qty{160}{MHz} tracks LOS closely through 16-QAM MCS~4 (\qty{339.4}{Mb/s} UDP, \qty{261.8}{Mb/s} TCP) before hitting the LDPC signal-to-noise ratio (SNR) cliff at MCS~5, yet still scales 8.9$\times$ UDP and 7.4$\times$ TCP across bandwidth despite \qty{-30.4}{dB} frequency-selective notches (\cref{fig:eval-isac}(a)).

\begin{figure}[t]
  \centering
  \sffamily\scriptsize\includegraphics{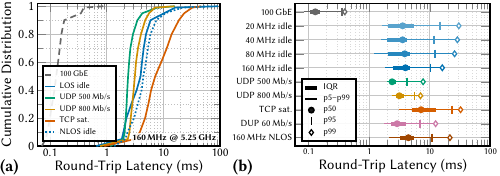}
  \vspace{-6pt}
  \caption{End-to-end Internet control message protocol (ICMP) RTT (voice access category \texttt{AC\_VO}, LOS vs.\ NLOS): (a)~2,000-packet CDFs and (b)~percentile spread.}
  \label{fig:eval-latency}
  \Description{Two-panel single-column PGFPlots figure: panel (a) plots log-scale 2000-packet empirical ICMP RTT CDFs from 0.06 to 100 ms across 100 GbE, LOS idle, UDP 500M, UDP 800M, TCP saturation, and NLOS idle (4.45 ms median, 21.53 ms p99, 0.5 percent loss); panel (b) shows a 10-row horizontal range-line breakdown (p5 to p99 whiskers, thick IQR bars, filled p50 dots, p95 ticks, and open p99 diamonds) across measured 100 GbE, 20/40/80/160 MHz idle, UDP 500M, UDP 800M, TCP sat., hardware PL UHR-DUP +60M (2.89 ms p50, 12.50 ms p99, 0 percent loss), and 160 MHz NLOS idle (2.13 ms p5, 4.45 ms p50, 10.86 ms p95, 21.53 ms p99).}
\end{figure}

End-to-end latency stays tight under heavy load (\cref{fig:eval-latency}, 2,000 voice-priority \texttt{AC\_VO} ICMP probes over a \qty{0.129}{ms} wired \qty{100}{GbE} baseline~\cite{online:10gtek_aoc}): loaded \qty{160}{MHz} WPA3 holds \qty{3.15}{ms} median and \qty{7.05}{ms} p99 under \qty{800}{Mb/s} UDP with zero loss (and \qty{4.45}{ms} median in deep NLOS).
Notably, loaded UDP outperforms idle links in tail latency because continuous traffic keeps the handset out of power-save micro-sleep; hardware UHR-DUP similarly removes idle wake-up jitter on dual-band links, cutting p99 RTT by 24.0$\times$ over reactive steering (\qty{27.3}{} vs.\ \qty{656.1}{ms}) while sustaining \qty{2.89}{ms} median under \qty{60}{Mb/s} load.

\begin{figure}[t]
  \centering
  \sffamily\scriptsize\includegraphics{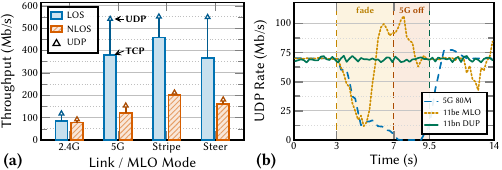}
  \vspace{-6pt}
  \caption{Dual-band STR MLO and PL UHR-DUP (\qty{80}{}+\qty{20}{MHz}, WPA3): (a)~LOS vs.\ NLOS downlink throughput and (b)~controlled \qty{5}{GHz} TX fade (\qty{70}{Mb/s} UDP, \qty{1.0}{s} sliding average over \qty{0.2}{s} bins).}
  \label{fig:eval-mlo}
  \Description{Two-panel single-column PGFPlots figure: panel (a) compares WPA3 downlink throughput across 2.4 GHz 20 MHz (LOS 84.7 TCP / 118.2 UDP; NLOS 78.2 TCP / 91.8 UDP), 5 GHz 80 MHz (LOS 380.0 TCP / 540.6 UDP; NLOS 120.7 TCP / 153.5 UDP), Wi-Fi 7 STR stripe (LOS 458.7 TCP, +20.7 percent / 551.3 UDP, +2.0 percent; NLOS 201.9 TCP, +67.3 percent / 211.5 UDP at 3.9 percent loss, +37.8 percent), and Wi-Fi 7 STR steer (LOS 366.5 TCP / 549.0 UDP; NLOS 160.3 TCP, +32.8 percent / 180.6 UDP); panel (b) plots a 14-second pre-warmed controlled 5 GHz Link-0 TX fade trace (-6 dB every 0.8 s from 3 to 6.2 s, mute 7 to 9.5 s) at 70 Mb/s UDP (1.0 s sliding window over 0.2 s raw bins) comparing single-link 5 GHz 80 MHz (36.4 percent loss, 2.4 s raw blackout, 1.78 Mb/s muted), Wi-Fi 7 11be MLO reactive steer (3.6 percent loss, 0.4 s raw blackout, 83.5 Mb/s muted), and Wi-Fi 8 11bn PL UHR-DUP (1.2 percent loss, 0.0 s raw blackout, 70.05 Mb/s raw fade mean, 68.4 Mb/s muted, 0 hardware drops, 0 stalls).}
\end{figure}

\textbf{Dual-band STR MLO and zero-blackout UHR-DUP failover.}
We evaluate dual-band WPA3 MLO at \qty{80}{}+\qty{20}{MHz} (\cref{fig:eval-mlo}(a)): although \name{}'s Link~0 supports \qty{160}{MHz} and Link~1 supports up to \qty{40}{MHz} on \qty{2.4}{GHz} (or \qty{80}{MHz} on \qty{5}{GHz}), the OnePlus~13 caps \qty{5}{GHz} to \qty{80}{MHz} during \qty{5}{}+\qty{2.4}{GHz} dual-band simultaneous (DBS) MLO and operates \qty{2.4}{GHz} at standard \qty{20}{MHz} coexistence width (where standalone \qty{2.4}{GHz} sustains 4096-QAM MCS~13 at \qty{118.2}{Mb/s} UDP and \qty{84.7}{Mb/s} TCP).
Under STR striping, bounding Link~0 bursts to the shared \qty{64}{KiB} TX dispatch FIFO prevents head-of-line starvation of Link~1.
Comparing LOS against deep NLOS reveals a clear band-propagation asymmetry: \qty{2.4}{GHz} suffers far less NLOS attenuation than \qty{5}{GHz}, retaining 92\% of its LOS TCP throughput whereas \qty{5}{GHz} \qty{80}{MHz} drops by 68\% as its RSSI falls \qty{29}{dB} below \qty{2.4}{GHz}.
Consequently, dual-band MLO delivers its largest gains under obstruction: in LOS, where \qty{5}{GHz} dominates by 4.5$\times$, STR striping adds +20.7\% TCP (\qty{458.7}{Mb/s}); in NLOS, the resilient \qty{2.4}{GHz} link rate-balances the pair, amplifying STR striping to +67.3\% TCP (\qty{201.9}{Mb/s}) and +37.8\% UDP (3.9\% loss, 86.2\% of the single-link sum), while PL fastpath steering (with opportunistic Link~1 overflow) adds +32.8\% TCP.

Under controlled \qty{5}{GHz} fading (\cref{fig:eval-mlo}(b), \qty{-6}{dB} steps every \qty{0.8}{s} followed by mute at \qty{70}{Mb/s} UDP; blackouts on raw \qty{0.2}{s} bins, plotted with \qty{1.0}{s} smoothing), single-link \qty{5}{GHz} blacks out for \qty{2.4}{s} (36.4\% loss; \qty{8.2}{s} in NLOS) and Wi-Fi~7 reactive steering incurs a \qty{0.4}{s} failover gap (3.6\% loss) plus post-switch burstiness.
Hardware UHR-DUP instead holds steady across fade, complete \qty{5}{GHz} mute, and recovery with \qty{0.0}{s} blackout, zero hardware drops, and 1.2\% total loss, sustaining \qty{62.7}{Mb/s} muted even under deep NLOS.

\textbf{Concurrent IEEE~802.11bf wireless sensing.}
Throughout live traffic (\cref{fig:eval-isac}), the non-blocking CSI tap exports 1.36~million snapshots with zero datapath stalls.
Wideband \qty{160}{MHz} sensing (1,992 tones, \qty{33.2}{dB} dynamic range) sharpens CIR delay resolution by 7.5$\times$ over a Parseval-normalized \qty{20}{MHz} slice (\qty{9.5}{} vs.\ \qty{70.9}{ns} mainlobe), cleanly separating the direct path from the OnePlus~13's \qty{-50}{ns} 2-TX cyclic shift diversity (CSD) peak (matching the \qty{20.6}{MHz} CFR comb in \cref{fig:eval-isac}(a)).
Under deep NLOS, AGC-compensated CFR drops \qty{15.0}{dB} with notches to \qty{-30.4}{dB}, while the echo-suppressed anechoic chamber keeps the CIR mainlobe compact (\qty{10.8}{ns}) alongside live micro-Doppler, 8-subchannel NPCA occupancy, and SD-FEC diagnostics without perturbing gigabit traffic.

\begin{figure}[t]
  \centering
  \sffamily\scriptsize\includegraphics{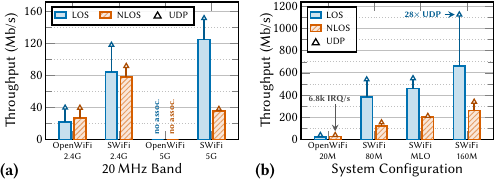}
  \vspace{-6pt}
  \caption{\name{} (WPA3) vs.\ OpenWiFi (WPA2) on RFSoC~4x2 (LOS vs.\ NLOS): (a)~\qty{20}{MHz} downlink and (b)~platform scaling.}
  \label{fig:eval-openwifi}
  \Description{Two-panel single-column PGFPlots figure comparing open-source OpenWiFi (802.11n 20 MHz WPA2-CCMP, ported to RFSoC 4x2) against SWiFi (802.11be WPA3-SAE) on the exact same RFSoC 4x2 board and OnePlus 13 smartphone across LOS (blue) and NLOS (red). Panel (a) shows 20 MHz downlink throughput: OpenWiFi 2.4 GHz reaches 21.8 Mb/s TCP and 39.7 Mb/s UDP in LOS (26.7/39.6 Mb/s in NLOS) versus SWiFi 84.7 Mb/s TCP and 118.2 Mb/s UDP in LOS (78.2/91.8 Mb/s in NLOS); on 5 GHz 20 MHz, OpenWiFi fails to complete association with the handset in both LOS and NLOS across the full RX gain sweep, whereas SWiFi achieves 124.9 Mb/s TCP and 151.5 Mb/s UDP in LOS (35.4/38.1 Mb/s in NLOS). Panel (b) compares full-platform downlink scaling from OpenWiFi 20 MHz peak (6.8k PS hardware interrupts/s) through SWiFi 80 MHz (380.0/540.6 Mb/s LOS), 80+20 MHz STR MLO (458.7/551.3 Mb/s LOS), and 160 MHz PL data plane (660.8/1125.6 Mb/s LOS and 261.8/339.4 Mb/s NLOS, 28x UDP and 25x to 30x TCP over OpenWiFi).}
\end{figure}

\textbf{Same-hardware comparison with open-source OpenWiFi.}
To benchmark \name{} against an established open-source FPGA Wi-Fi stack on identical RF hardware, we ported open-source OpenWiFi~\cite{jiao2020openwifi} (IEEE~802.11a/g/n, \qty{20}{MHz}; excluding the proprietary OpenWiFi+ extension) to the AMD RFSoC~4x2 board and released the port~\cite{online:openwifi_rfsoc}, bridging its unmodified \texttt{openofdm\_tx}/\texttt{rx}, \texttt{xpu}, and DMA cores onto our dual-band direct-RF RFDC front-end and Linux~6.12 \texttt{mac80211} driver (timing closed).
At \qty{2.4}{GHz} \qty{20}{MHz} (\cref{fig:eval-openwifi}(a)), \name{} with WPA3-SAE outperforms OpenWiFi (WPA2 only, as \texttt{sdr.ko} lacks 802.11w PMF) by 3.0$\times$ UDP and 3.9$\times$ TCP in LOS (2.3$\times$/2.9$\times$ in NLOS), while digital AGC avoids the close-LOS TCP dip caused by OpenWiFi's fixed-gain 12-bit receiver in this direct-RF port.
On idle probes, OpenWiFi's kernel path records a slightly lower median RTT (\qty{2.43}{} vs.\ \qty{3.57}{}--\qty{3.97}{ms} over \name{}'s user-space tunnel), but suffers 1.6\% loss and \qty{15.0}{ms} p99 tail latency, whereas \name{} sustains 0.0\% loss and \qty{7.78}{ms} p99 even under \qty{500}{Mb/s} load.
On \qty{5}{GHz} \qty{20}{MHz}, OpenWiFi transmits beacons and decodes handset probes across our full gain sweep yet fails to associate with the Wi-Fi~7 smartphone in either LOS or NLOS, whereas \name{} operates reliably across both regimes (8.6$\times$ UDP and 9.8$\times$ TCP over OpenWiFi in NLOS at \qty{160}{MHz}).
Architecturally, OpenWiFi's Linux SoftMAC saturates CPU~0 at \num{6300}--\num{6774} hardware interrupt requests (IRQs)/s at \qty{22}{}--\qty{40}{Mb/s}, whereas \name{}'s CPU-bypass PL data plane scales to \qty{1125.6}{Mb/s} UDP (28$\times$) and \qty{660.8}{Mb/s} TCP (25$\times$ peak NLOS; 30$\times$ LOS) on the identical RFSoC~4x2 board (\cref{fig:eval-openwifi}(b)).

\textbf{Multi-vendor concurrent client interoperability.}
Beyond the single-client chamber sweeps above, we verified live concurrent multi-client operation serving four unmodified commercial devices simultaneously: the OnePlus~13 (Qualcomm FastConnect~7900), an Apple iPhone~16~Pro, an Apple Watch, and a Windows laptop with a legacy Intel Wireless-AC~9560 adapter, all associating concurrently, obtaining DHCPv4 leases, and accessing the public Internet through \name{}'s \qty{100}{GbE} NAT uplink without client-side modification.

\section{Discussion and Future Work}
\label{sec:discussions}
\textbf{Multi-gigabit throughput scaling.}
Single-link \qty{160}{MHz} 1-SS already sustains over \qty{1.12}{Gb/s} encrypted over the air (\qty{1125.6}{Mb/s} WPA3 4096-QAM MCS~12; \qty{1114.0}{Mb/s} MCS~13).
Pairing Link~0 (\qty{160}{MHz}) and Link~1 (\qty{80}{MHz}) with dual \qty{5}{GHz} front-ends (or \qty{5}{}+\qty{6}{GHz} on RFSoC~DFE) and a client supporting \qty{160}{}+\qty{80}{MHz} STR MLO without our current handset's \qty{80}{MHz} DBS cap can push aggregate throughput past \qty{1.5}{Gb/s} using the existing \qty{2.16}{Gb/s} combined PHY and \qty{2.29}{Gb/s} inline \texttt{AES-256-GCMP} engine.

\textbf{Wider channels, MIMO, and multi-client capacity.}
With over 37\% of CLB LUTs, 60\% of DSP slices and BRAM, 31\% of URAM, and six of eight hardened SD-FEC engines still unused on RFSoC~4x2 (four ADCs and two DACs), the same board has room for \qty{320}{MHz} ($N=4096$) single-chain channels or $2\times 2$ receive diversity.
Scaling to $2\times 2$/$4\times 4$ multi-stream multiple-input multiple-output (MIMO) transmit and additional MLO links maps directly onto higher-channel-count RFSoC boards: because \siderix{} separates the compiled baseband core from declarative board descriptors, the same Rust specification targets AMD ZCU208 (8T8R with hardened SD-FEC)~\cite{device:zcu208}, ZCU216 (16T16R with fabric LDPC)~\cite{device:zcu216} as demonstrated in SORU~\cite{zhao2026soru}, and RFSoC~DFE boards such as ZCU670~\cite{device:zcu670} for full \qty{6}{GHz} direct-RF operation.
Growing the on-chip per-STA tables (currently 4 hardware unicast MLO key slots and 2 concurrent STA aggregation rings) into larger BRAM/\allowbreak URAM pools will support denser multi-client enterprise deployments at full line rate.

\textbf{Over-the-air validation of emerging Wi-Fi~8 modes.}
Because a commercial IEEE~P802.11bn handset was unavailable for these experiments, our live handset trials exercise every 802.11be-compatible capability (UHR-DUP, STR MLO, 8-subchannel NPCA CCA, PIFS narrowing, cyclic packet extension, 256-bit BA, and inline AEAD), while draft-only 11bn PHY modes ($2\times$LDPC, \texttt{dRU-106}, UHR-ELR, Co-SR, and low-latency preemption) are verified in real-IP Verilator and Vivado XSim.
Evaluating those 11bn-only modes over live RF between two \name{} boards is ongoing work.
Locking the board phase-locked loops (PLLs) to an external \qty{10}{MHz} GPSDO or ClockMatrix reference over the SoC's I\textsuperscript{2}C bus will also eliminate AP-side local-oscillator and sampling-clock drift for long-window CSI phase tracking.

\textbf{Higher bands and programmable wireless testbeds.}
Decoupling the compiled baseband from the RF front-end at the data converters lets the same \siderix{} workflow reach beyond sub-\qty{6}{GHz}.
Covering the full \qty{6}{GHz} Wi-Fi band (\qty{5.925}{}--\qty{7.125}{GHz}) exceeds Gen-3 RFSoC's \qty{6}{GHz} direct-RF ceiling, but maps directly onto RFSoC~DFE silicon (up to \qty{7.125}{GHz}) or wideband Analog Devices transceivers.
Within sub-\qty{6}{GHz}, combining wideband OFDM with non-blocking IEEE~802.11bf CSI enables over-the-air studies of smart radio environments, including measuring when passive reconfigurable intelligent surfaces provide practical link gains~\cite{salehi2026rethinking}.
At \qty{60}{GHz} IEEE~802.11ad/\allowbreak ay~\cite{std:ieee80211ad,std:ieee80211ay}, pairing high-speed converters with software-defined mmWave phased arrays~\cite{zhao2020mcube} extends this compiled baseband flow to multi-gigabit directional links, phased-MIMO radar~\cite{zheng2024hybradar}, and passive or programmable metasurfaces for coverage and sensing~\cite{zhao2026flowform,zheng2026metapolar,chen2026metavenom}.

\section{Related Work}
\label{sec:related}
\begin{table*}[t]
  \centering
  \caption{Feature comparison of open Wi-Fi research platforms and testbeds.}
  \label{tab:related-cmp}
  \scriptsize
  \setlength{\tabcolsep}{2.4pt}
  \renewcommand{\arraystretch}{1.12}
  \begin{tabularx}{\textwidth}{cllllll>{\raggedright\arraybackslash}X}
    \toprule
    \textbf{Platform} & \textbf{Standards} & \textbf{BW / QAM} & \textbf{RT Low-MAC} & \textbf{STR MLO} & \textbf{Data Plane \& Sec.} & \textbf{CSI / ISAC} & \textbf{Implementation Flow} \\
    \midrule
    \rowcolor{black!5}\texttt{gr-ieee802-11}~\cite{bloessl2018performance} & 11a/g/p & \qty{20}{MHz} / 64 & Host SW & No & Host SW / None & Offline PHY & GNU Radio (C++/Python) \\
    USRP/\textsc{Matlab}~\cite{online:matlab_wlan} & 11a--be/bn (sim) & \qty{320}{MHz} (sim) & Offline only & No & Offline only & Offline only & \textsc{Matlab} / Host SDR \\
    \rowcolor{black!5}WARP 802.11~\cite{murphy2006warp,online:mango80211} & 11a/g/n & \qty{20}{MHz} / 64 & HW SIFS/CSMA & No & MicroBlaze / Open & PHY tap & System Gen. + C \\
    OpenWiFi~\cite{jiao2020openwifi} & 11a/g/n & \qty{20}{MHz} / 64 & HW SIFS/CSMA & No & Linux PS / SW & CSI export & Manual Verilog + Linux \\
    \rowcolor{black!8}\textbf{\name{} (Ours)} & 11a/b/g/n/ax/be + 11bn & \qty{160}{}+\qty{80}{MHz} / 4096 & SIFS/CSMA/BA & Dual-Band + DUP & 100\,GbE PL + Enc. & 11bf CIR / Doppler & Rust with \siderix{} \\
    \bottomrule
  \end{tabularx}
\end{table*}

\textbf{Open FPGA Wi-Fi testbeds.}
OpenWiFi~\cite{jiao2020openwifi} and WARP~\cite{murphy2006warp,online:mango80211} demonstrated that FPGA low-MAC designs can meet strict IEEE~802.11 SIFS deadlines and interoperate with commercial clients, yet remain capped at IEEE~802.11a/g/n using manual Verilog or Xilinx System Generator flows (\cref{tab:related-cmp}).
Extending manual RTL across wideband 4096-QAM, multi-code LDPC, dual-band STR MLO, gigabit hardware aggregation, inline WPA3 encryption, and non-blocking CSI export incurs prohibitive design and verification cost.

\textbf{Host SDRs and commercial-NIC CSI tools.}
Host SDR frameworks such as Sora~\cite{tan2011sora} (which demonstrated real-time 802.11a/b/g on dedicated host cores), \texttt{gr-ieee802-11}~\cite{bloessl2018performance}, and USRP/\allowbreak\textsc{Matlab} toolchains~\cite{online:matlab_wlan} accelerate flexible PHY experimentation, but bus latency and OS jitter preclude deterministic \qty{16.0}{\us} SIFS turnaround at wideband Wi-Fi~7/8 rates~\cite{std:ieee80211ax,std:ieee80211be}.
Conversely, CSI extraction toolkits on commercial network interface cards (NICs), including the Linux 802.11n CSI Tool~\cite{halperin2011tool}, Nexmon~CSI~\cite{gringoli2019free}, and PicoScenes~\cite{jiang2022eliminating}, enable wireless sensing studies on fixed vendor silicon without exposing programmable PHY, low-MAC, or real-time IEEE~802.11bf~\cite{std:ieee80211bf} hardware control.

\textbf{RFSoC-based wireless platforms.}
AMD Zynq UltraScale+ RFSoCs have seen rapid adoption in wideband wireless research by uniting multi-\unit{GS/s} RF converters, programmable logic, high-speed Ethernet, and embedded ARM cores on one die.
For host-driven SDRs, Houdini~\cite{online:houdini} offers open RFSoC direct-RF hardware and front-ends, while \texttt{uhd-rfsoc}~\cite{cheng2026uhdrfsoc} streams timestamped IQ over \qty{100}{GbE} to unmodified USRP Hardware Driver (UHD) host software, leaving baseband and MAC execution on an external server.
In cellular testbeds, SORU~\cite{zhao2026soru} compiles an open-source 5G O-RAN split~7.2x radio unit with \siderix{}, and RFSoC-UE~\cite{liu2026rfsocue} builds a self-contained 5G user equipment on RFSoC hardware.
At mmWave frequencies, Pi-Radio~\cite{dhananjay2021piradio} and m3MIMO~\cite{haque2024m3mimo} pair RFSoC boards with custom transceivers for digital beamforming and multi-user MIMO.
\name{} complements these cellular and PHY-centric platforms with a standalone Wi-Fi~7/8 system interoperable with commercial Wi-Fi~7 clients that closes microsecond SIFS/CSMA loops, \qty{100}{GbE} aggregation, cut-through encryption, and live CSI export directly on-chip.

\textbf{Automated RTL generation, HLS, and AI-generated hardware.}
Hardware and wireless DSLs~\cite{bachrach2012chisel,koeplinger2018spatial,stewart2015ziria,zhao2023automatic} alongside HLS tools~\cite{online:vitis_hls,online:xls,kastner2018parallel,zhao2024flexible} boost productivity for individual DSP kernels, yet still leave full-stack multi-rate composition, vendor IP co-scheduling, and SoC wiring manual.
Recent large language model (LLM)-based flows generate Verilog directly from natural-language prompts~\cite{blocklove2023chipchat,thakur2024verigen,liu2025rtlcoder}, but remain limited to small, self-contained blocks: they struggle with FPGA timing and resource closure across multi-rate pipelines, vary stochastically across runs, and complicate full-stack cycle-accurate verification.
Building on the \siderix{} compiler and direct-RF infrastructure validated in SORU~\cite{zhao2026soru}, \name{} keeps design and iteration inside one executable Rust specification and relies on deterministic compilation and four-level verification to synthesize the full system fabric without hand-written protocol RTL.

\section{Conclusion}
We presented \name{}, an open-source, standalone dual-band STR MLO Wi-Fi~8 system compiled from single-source Rust onto an AMD RFSoC~4x2 with \siderix{}.
Integrating multi-generation PHYs, real-time low-MAC, a CPU-bypass \qty{100}{GbE} data plane, per-link line-rate inline encryption, and non-blocking IEEE~802.11bf CSI export into one FPGA fabric alongside a tailored ARM Linux high-MAC runtime removes both embedded CPU data-plane and manual-RTL bottlenecks.
Evaluated live over the air against an unmodified commercial Wi-Fi~7 smartphone, \name{} sustains over \qty{1.12}{Gb/s} encrypted 4096-QAM downlink (\qty{1125.6}{Mb/s} WPA3 UDP, \qty{667.3}{Mb/s} TCP), \qty{439.2}{Mb/s} uplink, zero-blackout Wi-Fi~8 UHR-DUP failover, \qty{3.15}{ms} loaded RTT, and concurrent ISAC.
All hardware artifacts, build flows, and system software are open-source at \url{https://github.com/siderix/swifi}.

\section*{Acknowledgments}
Google Gemini, Claude Code, and ChatGPT Codex were used in the agentic development and verification flow alongside \siderix{}.
This work was supported in part by NSF under Grant CNS-2346550.


\appendix
\crefalias{section}{appendix}
\section{Regulatory Compliance and Security}
\label{app:regulatory}
\textbf{Spectrum regulation and chamber testing.}
Although Wi-Fi uses unlicensed \qty{2.4}{GHz} and \qty{5}{GHz} bands, transmitters remain subject to regional rules (such as FCC Part~15 and ETSI EN~300~328/\allowbreak EN~301~893) governing transmit power, emission masks, spurious emissions, and dynamic frequency selection (DFS) radar avoidance in regulated \qty{5}{GHz} sub-bands.
Because \name{} is an open-source research system on a programmable direct-RF platform with an external front-end, it is not FCC-authorized or CE-marked and does not implement DFS radar detection (channel availability check).
All over-the-air experiments in this paper (both LOS and NLOS evaluations of \name{} and our RFSoC~4x2 port of OpenWiFi, including \qty{160}{MHz} tests at \qty{5.25}{GHz} spanning DFS channels 52--64) were conducted inside an RF anechoic chamber at low transmit power to prevent interference to surrounding networks.
Users operating \name{} outside an RF anechoic chamber must comply with local rules, select non-DFS channels across the entire occupied bandwidth, apply filtering and attenuation, and verify spectral masks.

\textbf{Security and sensing privacy.}
While \name{} implements WPA2/\allowbreak WPA3-SAE, 802.11w PMF, inline \texttt{AES-128-CCMP}/\allowbreak\texttt{AES-256-GCMP} with 48-bit PN replay protection, and SHA-256 bitstream integrity checks, it is an academic prototype without formal side-channel or penetration auditing.
Users should restrict its \qty{1}{GbE} dashboard and REST/\allowbreak SSE interface to trusted lab networks and avoid production security-critical deployment without independent hardening.
Because IEEE~802.11bf CSI export can reveal fine-grained motion signatures, all sensing tests used only our controlled devices inside the chamber with no bystander traffic; human-subject sensing requires consent and ethics review.

\section{On-Device Control Dashboard}
\label{app:dashboard}
\begin{figure*}[t]
  \centering
  \setlength{\fboxsep}{0pt}\setlength{\fboxrule}{0.35pt}%
  \begin{minipage}[t]{0.32\textwidth}
    \kern0pt\centering
    \fcolorbox{black!20}{white}{\includegraphics[width=\dimexpr\linewidth-0.7pt\relax]{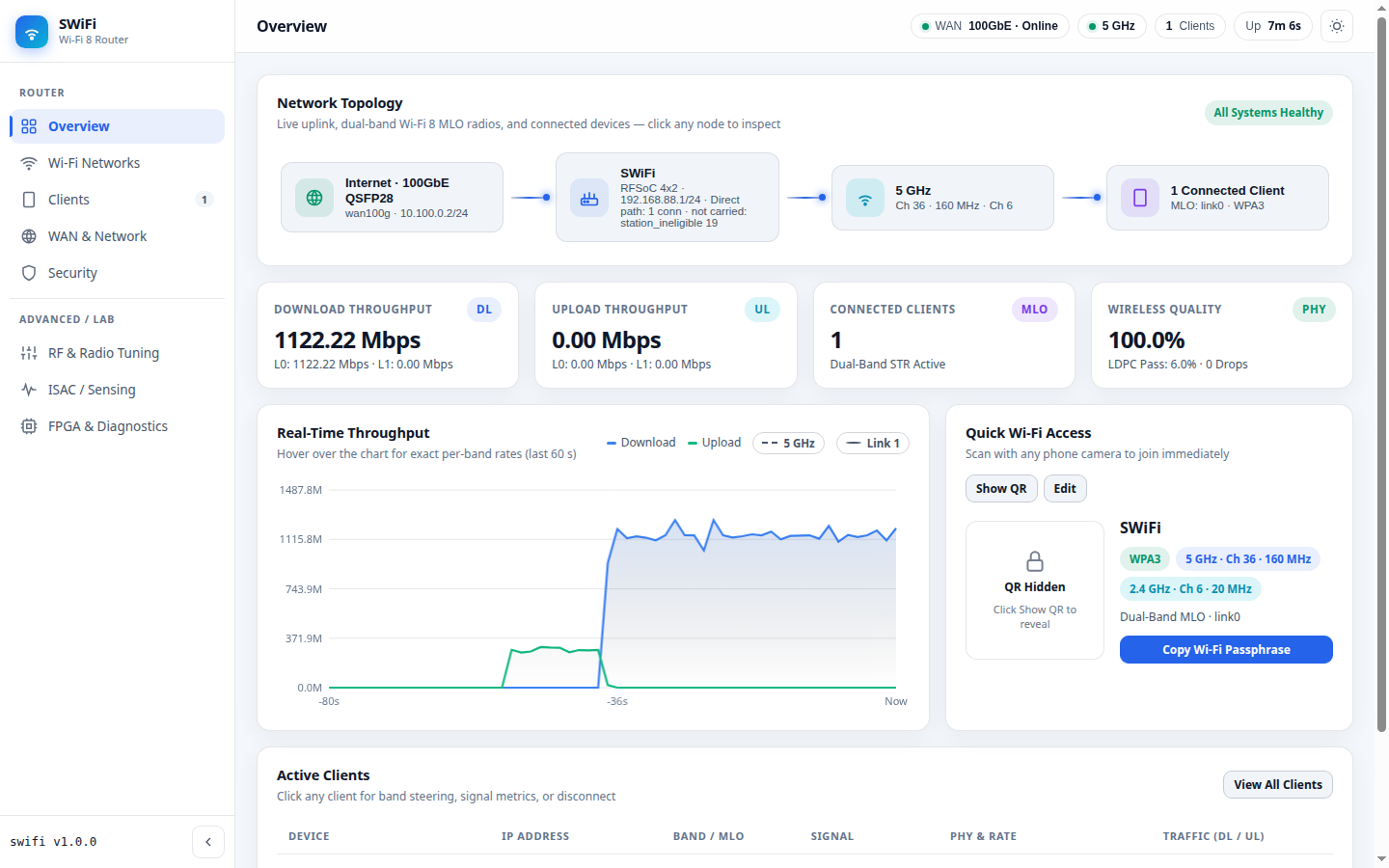}}\par\nointerlineskip\vspace{2.5pt}%
    {\scriptsize\sffamily\textbf{(a)} Overview: \qty{100}{GbE} topology and throughput.\par}
  \end{minipage}\hfill%
  \begin{minipage}[t]{0.32\textwidth}
    \kern0pt\centering
    \fcolorbox{black!20}{white}{\includegraphics[width=\dimexpr\linewidth-0.7pt\relax]{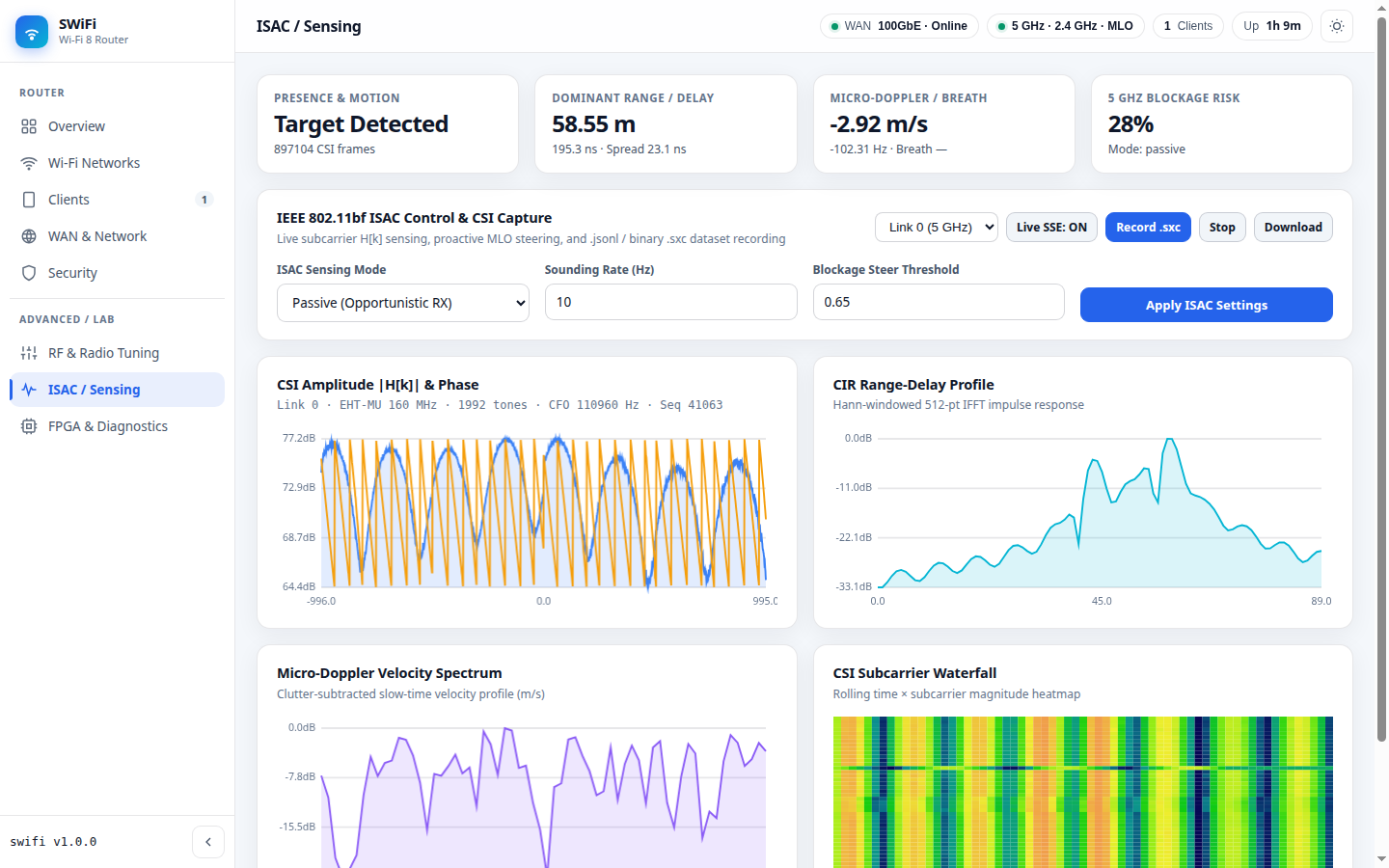}}\par\nointerlineskip\vspace{2.5pt}%
    {\scriptsize\sffamily\textbf{(b)} IEEE~802.11bf ISAC: CSI, CIR, and Doppler.\par}
  \end{minipage}\hfill%
  \begin{minipage}[t]{0.32\textwidth}
    \kern0pt\centering
    \fcolorbox{black!20}{white}{\includegraphics[width=\dimexpr\linewidth-0.7pt\relax]{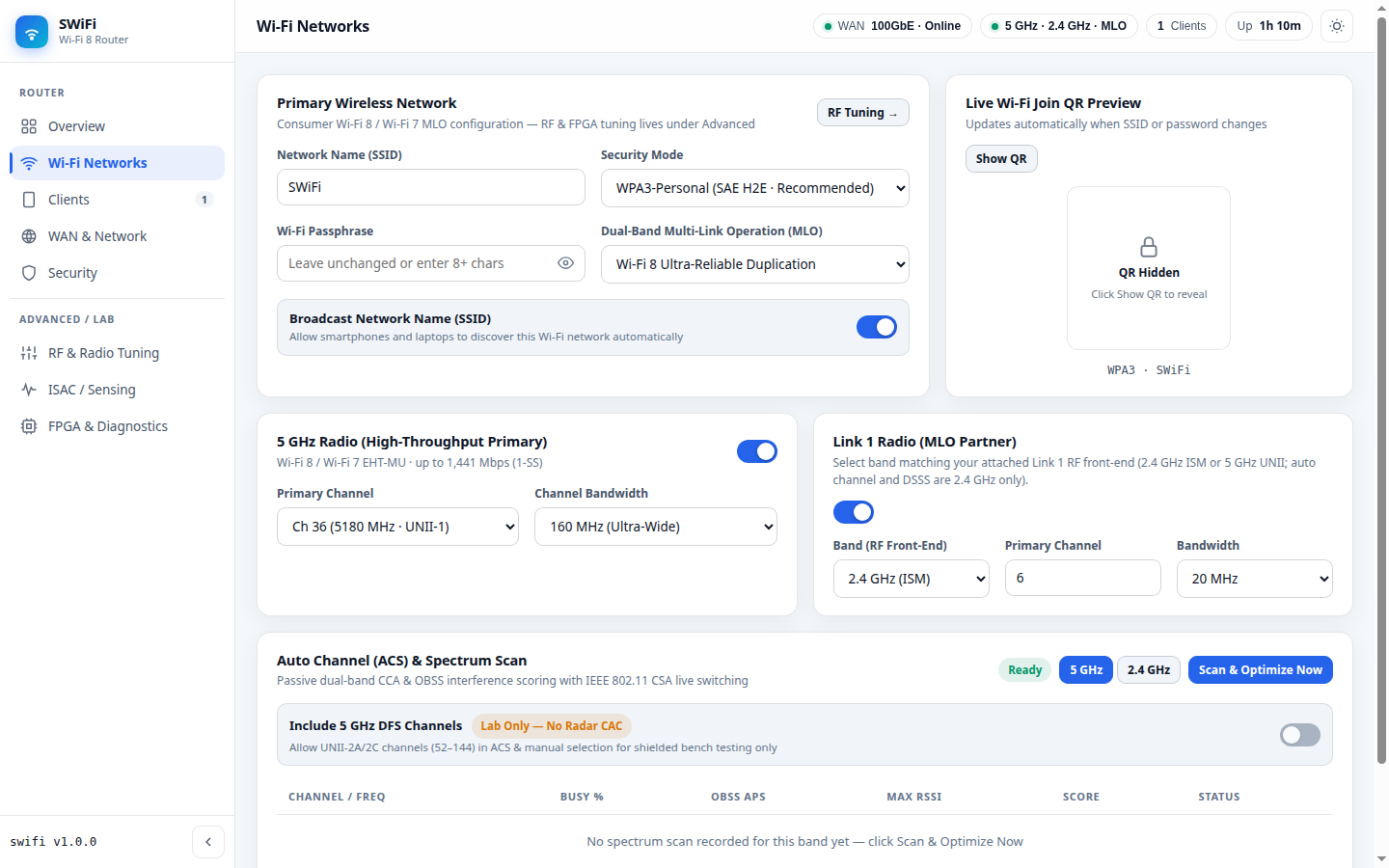}}\par\nointerlineskip\vspace{2.5pt}%
    {\scriptsize\sffamily\textbf{(c)} Wi-Fi \& MLO: dual-band radios and WPA3.\par}
  \end{minipage}\\[8pt]
  \begin{minipage}[t]{0.32\textwidth}
    \kern0pt\centering
    \fcolorbox{black!20}{white}{\includegraphics[width=\dimexpr\linewidth-0.7pt\relax]{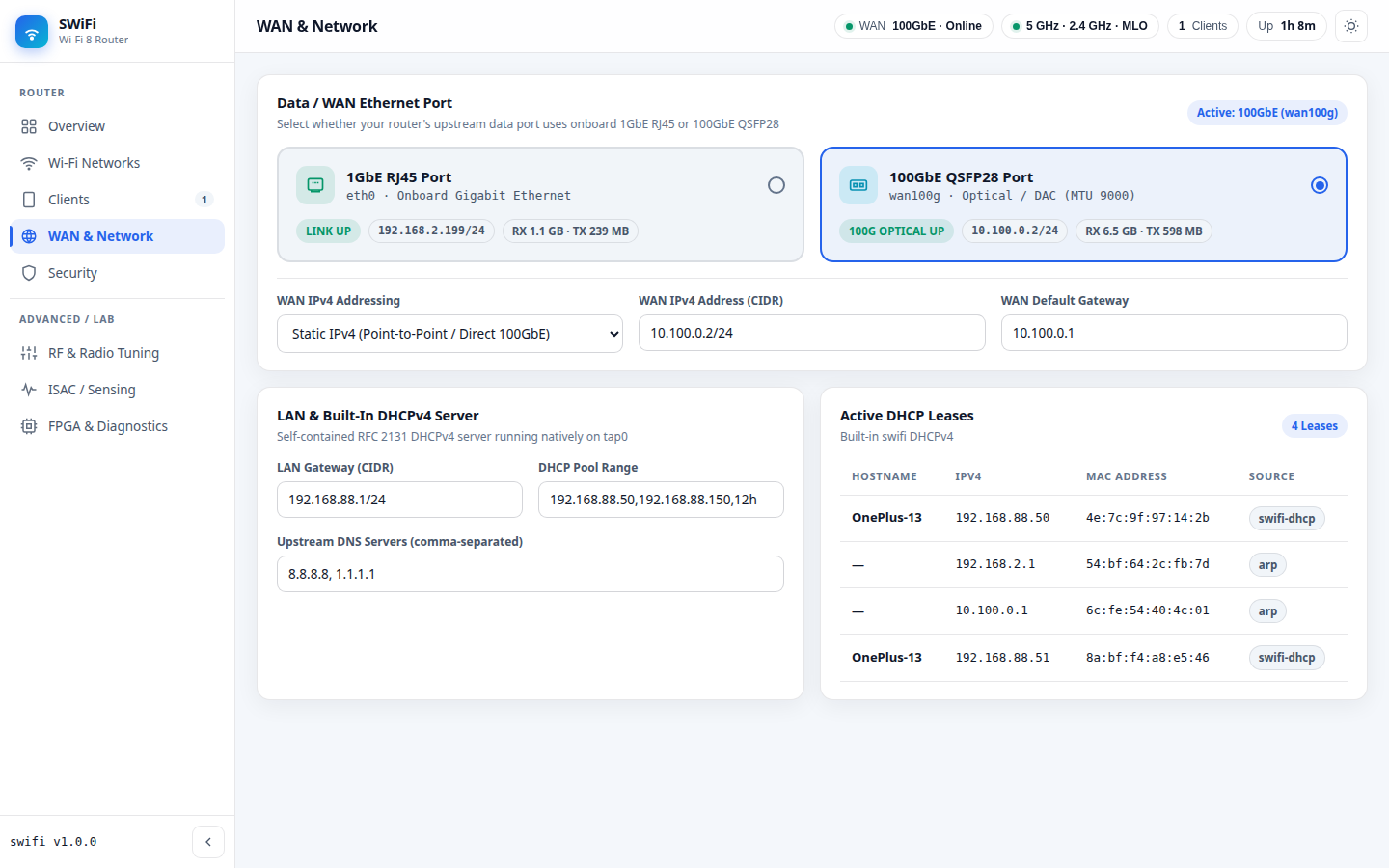}}\par\nointerlineskip\vspace{2.5pt}%
    {\scriptsize\sffamily\textbf{(d)} WAN: \qty{100}{GbE} QSFP28 / \qty{1}{GbE} RJ45.\par}
  \end{minipage}\hfill%
  \begin{minipage}[t]{0.32\textwidth}
    \kern0pt\centering
    \fcolorbox{black!20}{white}{\includegraphics[width=\dimexpr\linewidth-0.7pt\relax]{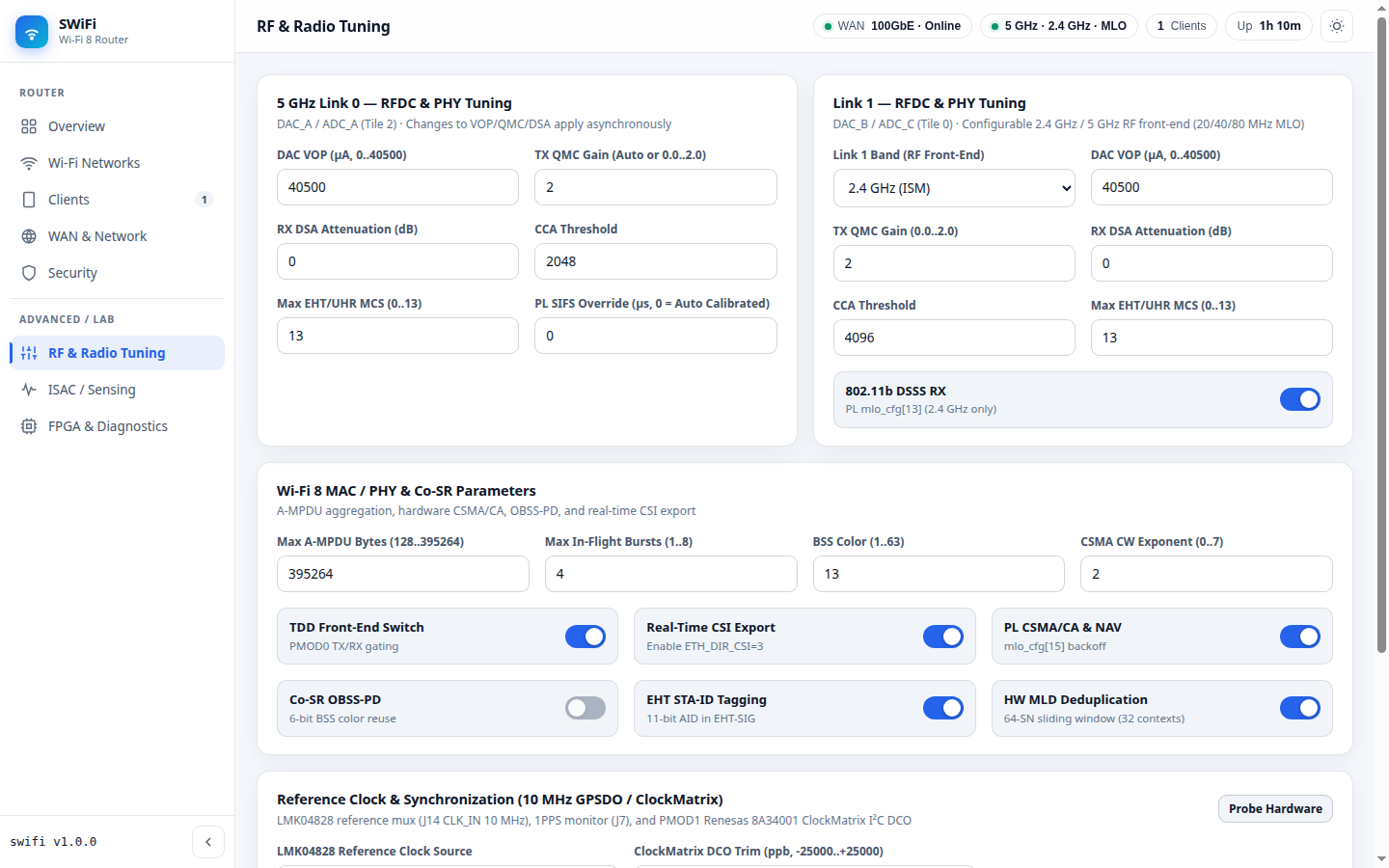}}\par\nointerlineskip\vspace{2.5pt}%
    {\scriptsize\sffamily\textbf{(e)} RF \& Wi-Fi~8: RFDC and UHR tuning.\par}
  \end{minipage}\hfill%
  \begin{minipage}[t]{0.32\textwidth}
    \kern0pt\centering
    \fcolorbox{black!20}{white}{\includegraphics[width=\dimexpr\linewidth-0.7pt\relax]{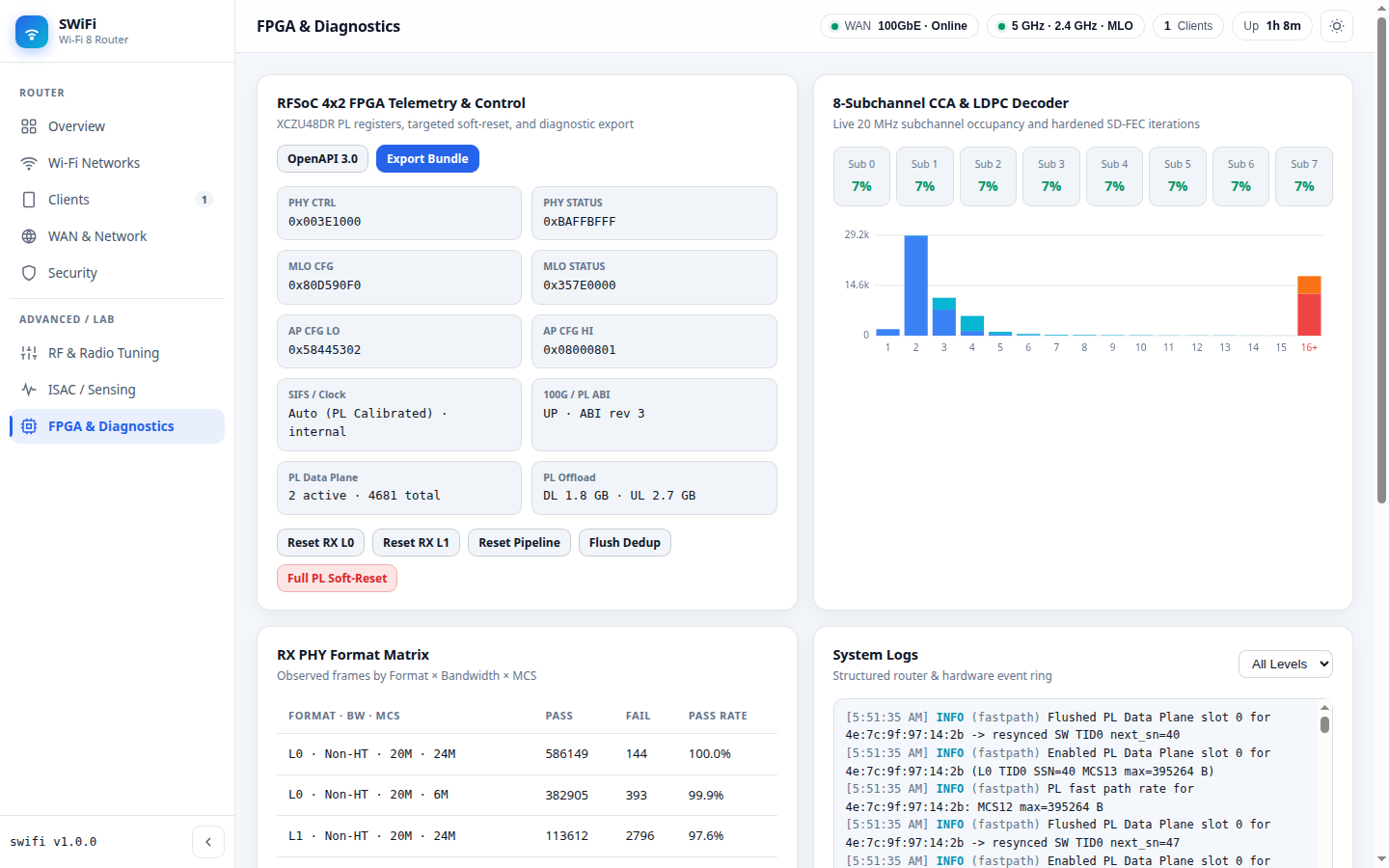}}\par\nointerlineskip\vspace{2.5pt}%
    {\scriptsize\sffamily\textbf{(f)} FPGA diagnostics: NPCA CCA and SD-FEC.\par}
  \end{minipage}
  \caption{Illustrative live snapshots of the on-device \name{} control dashboard on RFSoC~4x2 (displaying configured AP bandwidths and cumulative PHY/link telemetry).}
  \Description{Six console views of the SWiFi embedded web dashboard showing (a) system overview, (b) IEEE 802.11bf ISAC sensing, (c) Wi-Fi and MLO setup, (d) WAN and network configuration, (e) per-link RFDC and Wi-Fi 8 tuning, and (f) FPGA telemetry with 8-subchannel NPCA CCA and hardened SD-FEC iteration histograms.}
  \label{fig:dashboard}
\end{figure*}
\name{} bundles a self-contained web dashboard and Open\-API~3.0 REST/SSE server inside the statically linked \texttt{swifi} binary on ARM Linux, served over the onboard \qty{1}{GbE} RJ45 port or any management interface with no external web assets.
\Cref{fig:dashboard} captures six live views from the RFSoC~4x2 system: (a)~system overview and real-time throughput, (b)~IEEE~802.11bf CSI, CIR, and micro-Doppler sensing with \texttt{.sxc}/\texttt{.jsonl} recording, (c)~dual-band Wi-Fi and MLO configuration with WPA3-SAE and automatic channel selection, (d)~\qty{100}{GbE} QSFP28 vs.\ \qty{1}{GbE} RJ45 WAN status and DHCPv4 leases, (e)~per-link RFDC and Wi-Fi~8 PHY/MAC controls, and (f)~FPGA diagnostics including 8-subchannel NPCA occupancy and hardened SD-FEC iteration histograms.
All telemetry streams over SSE in user space without perturbing the \qty{100}{GbE} PL data plane.

\section{Exploring More from \siderix{}}
\label{app:siderix}
\siderix{}~\cite{online:siderix} (\url{https://siderix.io}) is an automated software-to-hardware compilation and verification platform that deterministically compiles standard Rust into synthesizable FPGA and ASIC RTL with multi-level co-simulation and co-verification against the executable source.
Beyond \name{} (\url{https://github.com/siderix/swifi}), additional open-source hardware systems compiled end-to-end with \siderix{} are hosted at \url{https://github.com/siderix}:
\begin{itemize}
  \item \textbf{SORU}~\cite{zhao2026soru} (\url{https://github.com/siderix/soru}): an open-source 5G O-RAN Split~7.2x Category~A radio unit for AMD RFSoC boards (ZCU208, ZCU216, and RFSoC~4x2), supporting \qty{20}{}/\qty{40}{}/\qty{100}{MHz} TDD carriers and commercial 5G smartphones.
  \item \textbf{SLLM} (\url{https://github.com/siderix/sllm}): an open-source FPGA large language model inference accelerator on AMD RFSoC~4x2 streaming W4-g128 quantized weights across concurrent PS and PL DDR4 memory channels (Llama~3, Mistral, Qwen~3, and Gemma~4).
  \item \textbf{SVVP} (\url{https://github.com/siderix/svvp}): an open-source bulk-synchronous parallel (BSP) 2D-torus FPGA accelerator for 2-state and 4-state behavioral Verilog simulation on AMD RFSoC~4x2 and TUL PYNQ-Z2, executing compiled designs on a fixed bitstream without per-DUT synthesis.
  \item \textbf{SGAMES} (\url{https://github.com/siderix/sgames}): a standalone 1080p HDMI FPGA arcade console with six games on TUL PYNQ-Z2, executing game logic, tilemap/sprite graphics, and DVI TMDS encoding autonomously in programmable logic.
\end{itemize}

\end{document}